\documentclass[aps,prd,preprint,superscriptaddress,nofootinbib,floatfix]{revtex4-2}
\usepackage{amsmath,amssymb,graphicx,xcolor,slashed}
\usepackage{booktabs,multirow}
\usepackage{hyperref}
\usepackage[a4paper,total={7in,10in}]{geometry}

\hypersetup{colorlinks=true,citecolor=blue,linkcolor=blue,urlcolor=blue}

\begin{document}
\title{Kinematic Footprints of New Physics in the Four-Fold Angular Distribution of $B^-\to D^{*0}(\to D\pi)\,\tau^-\bar\nu_\tau$}
\author{Saira Kanwal}\affiliation{Department of Physics, International Islamic University, Islamabad 44000, Pakistan.}
\author{Tahira Yasmeen}\affiliation{Department of Physics, International Islamic University, Islamabad 44000, Pakistan.}
\author{Saba Shafaq}\affiliation{Theoretical Physics, National Center for Physics, Islamabad 45320, Pakistan.}
\author{Ishtiaq Ahmed}\affiliation{Theoretical Physics, National Center for Physics, Islamabad 45320, Pakistan.}
\author{Zeba Kanwal}\affiliation{Department of Physics, International Islamic University, Islamabad 44000, Pakistan.}
\begin{abstract}
In this work, we study the complete four-fold angular distribution of the semileptonic decay $B^-\to D^{*0}(\to D\pi)\,\tau^-\bar\nu_\tau$ as a probe of charged-current new physics (NP). Motivated by the persistent tension in lepton-flavor-universality ratios and by the Belle measurement of the complete set of angular coefficients in the light-lepton modes, we focus on the experimentally more challenging $\tau$ channel. For this purpose, we use a model-independent low-energy weak effective theory (WET) with left-handed neutrinos and study the normalized angular coefficients $\hat J_i$ both as functions of the recoil variable $w$ and as averages in three recoil bins. The numerical analysis uses the Wilson-coefficient benchmark regions obtained in the 2024 Fit-A analysis of Ref.~\cite{Yasmeen:2024PTEP}. Our results show that several angular coefficients have characteristic recoil-dependent deviations from the Standard Model (SM), with the recoil region of largest sensitivity depending on the observable and on the NP scenario. In particular, the complex scalar--tensor benchmark generates a nonzero $\hat J_7$ and makes this coefficient sensitive to imaginary interference terms. We hope that the recoil-dependent patterns presented here will be useful in future measurements of $B\to D^*\tau\bar\nu_\tau$ and in discriminating among different Lorentz structures of possible NP interactions.
\end{abstract}
\maketitle
\section{Introduction}\label{int}
Lepton-flavor universality (LFU) is one of the basic features of the Standard Model (SM). Apart from the effects of the charged-lepton masses, the three generations of charged leptons have universal electroweak gauge interactions. In this context, semileptonic $b\to c\ell\bar\nu_\ell$ decays provide an important testing ground for the SM and for possible charged-current new physics (NP). The ratios $R(D)$ and $R(D^*)$ are particularly useful because a significant part of the CKM and hadronic uncertainties cancels in these observables. The HFLAV CKM~2025 semileptonic combination gives $R(D)=0.358\pm0.024$ and $R(D^*)=0.281\pm0.011$, with correlation $\rho=-0.374$ \cite{HFLAV:2026update}. Using the arithmetic-average SM benchmark displayed on the same HFLAV page gives a combined discrepancy of about $3.8\sigma$, although the quoted significance changes appreciably with the SM theory inputs. The Belle~II hadronic-tag values entering that HFLAV combination as preliminary CKM~2025 results have now been released as $R(D)=0.439\pm0.055_{\rm stat}\pm0.046_{\rm syst}$ and $R(D^*)=0.242\pm0.019_{\rm stat}\pm0.016_{\rm syst}$ \cite{BelleII:2026RD}. These measurements are consistent with both the SM and previous measurements, but are not included in the 2024 Fit-A benchmark analysis employed in this work. Other observables, such as $R(J/\psi)$, $R(\Lambda_c)$, $P_\tau(D^*)$, and $F_L(D^*)$, provide complementary information on the allowed NP interactions.

The earlier experimental evidence and the extensive phenomenological analyses have motivated the study of semileptonic $B$ decays and other flavor observables in different NP frameworks \cite{Fedele:2022xyz,Blanke:2018yud,Blanke:2019qrx,Dutta:2013qaa,Dutta:2017xmj,Dutta:2017wpq,Dutta:2018jxz,Azatov:2018kzb,Heeck:2018ntp,Li:2016vvp,Aaij:2014ora,Caprini:1997mu,Bailey:2014tva,Sakaki:2013bfa}. The extraction of the charged-current couplings also depends on the treatment of hadronic form factors and on the theoretical description of inclusive and exclusive decays \cite{Ligeti:2016npd,Abdesselam:2019wbt,Abdesselam:2019dgh,Aaij:2017tyk,Murphy:2018sqg,Kamali:2018fhr,Grossman:1994ax,Colangelo:2016ymy,Aaij:2022abc,Detmold:2015aaa}. Experimental measurements by BaBar \cite{Lees:2012xj,Lees:2013uzd}, Belle \cite{Huschle:2015rga,Sato:2016svk,Abdesselam:2016xqt,Belle:2019rba}, and LHCb \cite{Aaij:2015yra,Aaij:2017uff} played an important role in establishing the historical $R(D^{(*)})$ tension. The SM predictions and the interpretation of these measurements have been examined using complementary phenomenological and lattice-QCD inputs \cite{Lees:2012xj,Lees:2013uzd,Fajfer:2012vx,Kamenik:2008tj,Amhis:2016xyh,Bailey:2015xy,Bailey:2012jg,Aoki:2016frl}. Earlier HFLAV averages refer to their corresponding data-taking periods and should not be confused with the CKM~2025 values quoted above.

Beyond $R(D^{(*)})$, measurements and theoretical studies of $R(J/\psi)$ and related observables have provided further tests of the same charged-current transition \cite{LHCbStatus,Watanabe:2017mip,Chauhan:2017uil,Cohen:2018dgz,Tran:2018kuv,Issadykov:2023afe,Azizi:2019aaf}. The $\Lambda_b$ semileptonic measurements and predictions likewise give complementary information on lepton-flavor universality. The $\tau$ polarization and the longitudinal $D^*$ polarization have also been investigated as probes of the different Lorentz structures \cite{Hirose:2016wfn,Hirose:2017dxl,Tanaka:2012nw,Asadi:2018sym,Alok:2016qyh,Tanaka:2010se}. More recent developments in global fits, semileptonic form factors, and measurements are discussed in the literature \cite{Iguro:2022yzr,Cui:2023bzr,belle:2,LHCB:1,LHCB:2}; the numerical results in this work nevertheless retain the explicitly identified 2024 Fit-A benchmark definitions.

The complementarity of rate ratios, helicity observables, and the form-factor description was already emphasized in the original theoretical literature \cite{Fedele:2022xyz,Blanke:2018yud}. A convenient overview of the effective-theory treatment of these semileptonic processes is given in Ref.~\cite{16}. The earlier study of angular coefficients in the $\tau$ channel is particularly relevant for the present choice of observables \cite{2}.

The LFU ratios alone do not contain the complete information on the Lorentz structure of the decay amplitude. The full angular distribution of
$\bar B(p)\to D^*(p',\epsilon)(\to D\pi)\,\ell(k_1)\bar\nu_\ell(k_2)$
contains several angular coefficient functions that probe different helicity amplitudes and their interference terms \cite{14of61,15of61,16of61,17of61,18of61}. Recently, Belle measured the complete set of angular coefficients in the light-lepton $(e,\mu)$ modes in four bins of the hadronic recoil variable
\begin{equation}
w=\frac{m_B^2+m_{D^*}^2-q^2}{2m_Bm_{D^*}},
\end{equation}
and found no significant difference between the electron and muon angular distributions \cite{33}. These measurements provide a well-defined experimental convention and motivate a corresponding study of the $\tau$ mode, where the larger lepton mass makes the scalar, tensor, and helicity-suppressed contributions more important.

For the decay-level analysis in the present work, the appropriate model-independent framework is the low-energy weak effective theory (WET). We assume left-handed neutrinos and include vector, scalar/pseudoscalar, and tensor operators. It is important to distinguish this low-energy WET description from the Standard Model Effective Field Theory (SMEFT) above the electroweak scale. In the linear dimension-six SMEFT, the right-handed charged-current coefficient that matches onto $C_V^R$ is lepton-flavor universal. A $\tau$-specific or otherwise lepton-nonuniversal $C_V^R$ requires higher-dimensional SMEFT effects or a non-linear electroweak realization \cite{Burgess:2022beyond}. Consequently, the nonuniversal $C_V^R$ cases considered below should be understood as phenomenological WET benchmarks and not as minimal dimension-six SMEFT scenarios.

In this work, we study $B^-\to D^{*0}(\to D\pi)\tau^-\bar\nu_\tau$ in one-dimensional (1D) and two-dimensional (2D) NP benchmark scenarios. In order to identify the recoil regions where the NP effects are most visible, we consider both the continuous $w$ dependence and the bin averages
\begin{equation}
\langle\hat J_i\rangle_{\rm bin}=\frac{1}{\Delta w}\int_{w_{\rm min}}^{w_{\rm max}}\hat J_i(w)\,dw,
\qquad \Delta w=w_{\rm max}-w_{\rm min}.
\end{equation}
Here the bin average is distinguished from the unnormalized bin integral $\bar J_i^a=\int_{\Delta w^{(a)}}J_i(w)\,dw$ used in Ref.~\cite{1}. The WC benchmark regions are taken from the 2024 Fit-A analysis of Ref.~\cite{Yasmeen:2024PTEP}; an updated global fit based on the later experimental measurements would correspond to a different set of input regions \cite{HFLAV:2026update,BelleII:2026RD}.

The paper is organized as follows. In Sec.~\ref{ham}, we give the WET Hamiltonian and the complete angular distribution. In Sec.~\ref{NP}, we discuss the continuous distributions, the bin-wise analysis, and selected correlations among the angular observables. Our main conclusions are summarized in Sec.~\ref{con}. The hadronic matrix elements and the angular coefficient functions used in the numerical analysis are collected in the appendices.
\section{Theoretical Framework}\label{ham}
For left-handed neutrinos, we use the low-energy WET Hamiltonian for $b\to c\ell\bar\nu_\ell$ \cite{Murgui:2019czp}:
\begin{align}
H_{\rm eff}^{b\to c\ell\bar\nu_\ell}
&=\frac{G_F}{\sqrt2}V_{cb}\Big\{(1+C_V^L)
(\bar c\gamma_\mu(1-\gamma_5)b)(\bar\ell\gamma^\mu(1-\gamma_5)\nu_\ell)\nonumber\\
&\quad+C_V^R(\bar c\gamma_\mu(1+\gamma_5)b)
(\bar\ell\gamma^\mu(1-\gamma_5)\nu_\ell)\nonumber\\
&\quad+C_S(\bar c b)(\bar\ell(1-\gamma_5)\nu_\ell)
+C_P(\bar c\gamma_5 b)(\bar\ell(1-\gamma_5)\nu_\ell)\nonumber\\
&\quad+C_T(\bar c\sigma_{\mu\nu}(1-\gamma_5)b)
(\bar\ell\sigma^{\mu\nu}(1-\gamma_5)\nu_\ell)\Big\}+\text{h.c.},
\end{align}
where $\sigma_{\mu\nu}=\tfrac{i}{2}[\gamma_\mu,\gamma_\nu]$. Our scalar/pseudoscalar convention is
\begin{equation}
C_S=C_S^R+C_S^L,\qquad C_P=C_S^R-C_S^L.
\end{equation}
For a pseudoscalar-to-vector $B\to D^*$ transition, the scalar density does not contribute; the chiral scalar WCs enter through the pseudoscalar combination $C_P$. The constraints on charged-current vector couplings have also been analyzed using light-lepton data and correlated flavor observables \cite{Jung:2018a}. The nonuniversal $C_V^R$ scenarios considered here are treated as phenomenological WET benchmarks \cite{Burgess:2022beyond}.
\subsection{Angular Distributions}
\noindent The four-body differential decay distribution for 
$ B^- \rightarrow D^{*0}(\rightarrow D\pi)\,\ell^-\,\bar{\nu}_\ell
$ can be expressed in terms of angular coefficients $J_i(w)$ and the three independent kinematic angles $(\theta,\theta_V,\phi)$. We adopt the standard kinematic convention for angular variables with hadronic polar angle $\theta_V$ defined as the angle of the outgoing $D$ meson in the $D^*$ rest frame measured antiparallel to the $B$-meson momentum. The leptonic polar angle $\theta$ is the angle between the charged lepton and the $B$ meson evaluated in the virtual $W$-boson (dilepton) rest frame. Finally, the azimuthal angle $\phi$ is the angle between the normal vectors of the hadronic $(D,\pi)$ and leptonic $(\ell,\bar{\nu}_\ell)$ decay planes measured in the $B$-meson rest frame. 
\begin{figure}[htbp]
\centering
\includegraphics[width=0.72\textwidth]{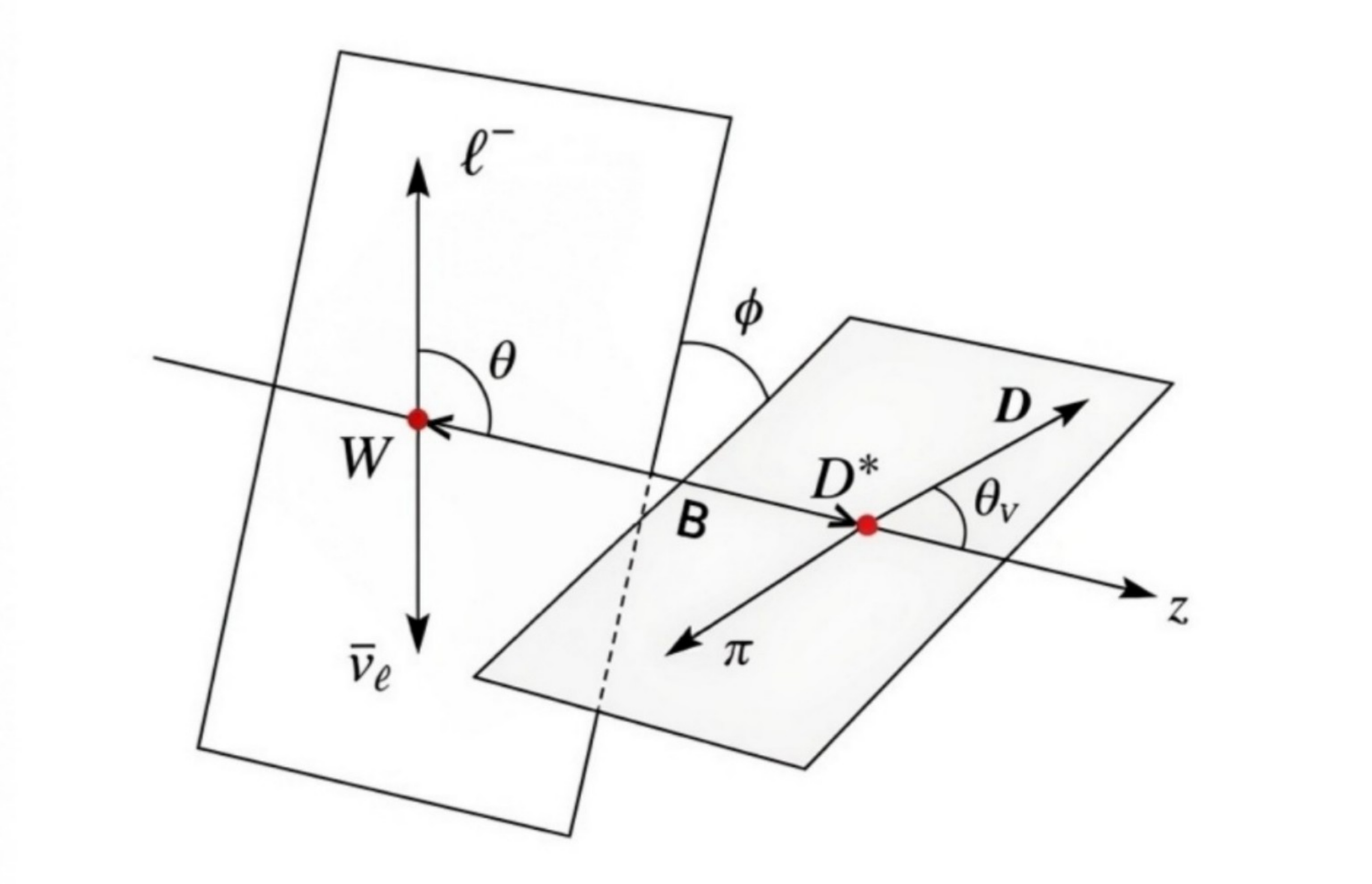}
\caption{Kinematic configuration of the decay $B^-\to D^{*0}(\to D\pi)\,\ell^-\bar\nu_\ell$, illustrating the leptonic and hadronic decay planes and the angular convention used in the analysis.}
\label{fig:kinematics}
\end{figure}
The full angular distribution is parameterized as \cite{1}
\begin{align}
\frac{d\Gamma(\bar{B}\to D^{*}\ell\bar{\nu}_\ell)}{dw\,d\cos\theta\,d\cos\theta_V\,d\phi}
&= \frac{2G_F^2\,\eta_{\text{EW}}^2\,|V_{cb}|^2\,m_B^4\,m_{D^*}}{2\pi^4} \left(1-\frac{m_\ell^2}{q^2}\right)^2 \Bigg[ \left(J_{1s}\sin^2\theta_V + J_{1c}\cos^2\theta_V\right) \notag\\
&\quad + \left(J_{2s}\sin^2\theta_V + J_{2c}\cos^2\theta_V\right)\cos2\theta + J_3\sin^2\theta_V\sin^2\theta\cos2\phi \notag\\
&\quad + J_4\sin2\theta_V\sin2\theta\cos\phi + J_5\sin2\theta_V\sin\theta\cos\phi \notag\\
&\quad + \left(J_{6s}\sin^2\theta_V + J_{6c}\cos^2\theta_V\right)\cos\theta + J_7\sin2\theta_V\sin\theta\sin\phi \notag\\
&\quad + J_8\sin2\theta_V\sin2\theta\sin\phi + J_9\sin^2\theta_V\sin^2\theta\sin2\phi \Bigg]
\label{ang}
\end{align}
Following Refs.~\cite{1,2}, the angular coefficients
$J_i$ and $I_i$ are related through
\begin{equation}
J_i(w)=k_i F_\ell(w) I_i(w),
\end{equation}
where
\begin{equation}
F_\ell(w)=\frac{3p_{D^*}}{2^{10}m_B^5}
,
\qquad
k_i=
\begin{cases}
-1,&i=4,6s,6c,8,\\
+1,&\text{otherwise}.
\end{cases}
\label{eq:JI-map}
\end{equation}
The lepton-mass-dependent phase-space factor is
particularly important for the final-state
$\tau$ lepton.
where $p_{D^*}=\sqrt{\lambda(m_B^2,m_{D^*}^2,q^2)}/(2m_B)$ is the magnitude of the $D^*$ three-momentum in the $B$-meson rest frame. The factors $k_i$ account for the sign conventions relating $J_i$ and $I_i$. The coefficient functions $I_i$ depend on the hadronic form factors, the momentum transfer $q^2$ (or $w$), and the WCs. For $i=1s,\ldots,6c$, they can be decomposed into SM, pure-NP, and interference contributions, including the $PR$, $PT$, and $RT$ interference terms.
\begin{align}
I_i &= \left|1+ {C_V^L}\right|^2 I_i^{SM} + \left| {C_V^R}\right|^2\, I_i^{NP,R} + \left|C_P\right|^2\, I_i^{NP,P} + \left|C_T\right|^2 I_i^{NP,T} + 2\,\text{Re}\left[ {C_V^R} \left(1+  {C_V^L}^*\right)\right] I^{INT,R}_i \notag \\
&\quad + 2\,\text{Re}\left[C_P\left(1+ {C_V^L}^*\right)\right]I_i^{INT,P} + 2\,\text{Re}\left[C_T\left(1+ {C_V^L}^*\right)\right]I_i^{INT,T} + 2\,\text{Re}\left[{C_V^R}C_T^*\right] I_i^{INT,RT} \notag \\
&\quad + 2\,\text{Re}\left[C_PC_T^*\right]\,I_i^{INT,PT} + 2\,\text{Re}\left[C_P{C_V^R}^*\right] I_i^{INT,PR}
\end{align}
The coefficients $I_7$, $I_8$, and $I_9$ are sensitive to imaginary interference combinations of WCs. In the restricted benchmarks used here, $I_8$ and $I_9$ vanish, whereas a complex scalar--tensor benchmark can generate $I_7$. A nonzero T-odd coefficient is sensitive to complex phases. Related angular studies are available in \cite{1405.3719v3}. However, one should not identify a nonzero $I_7$ by itself with CP violation: a CP-odd interpretation requires the corresponding CP-conjugate distribution and a consistent treatment of strong or absorptive phases and angular conventions \cite{Duraisamy:2013cp}.
\begin{align}
I_7 &= 2\,\text{Im}\left[ {C_V^R}\left(1+{C_V^L}^*\right)\right]\,I_7^{INT,R} + 2\,\text{Im}\left[C_P\left(1+{C_V^L}^*\right)\right]\,I_7^{INT,P} + 2\,\text{Im}\left[C_T\left(1+{C_V^L}^*\right)\right]\,I_7^{INT,T} \notag \\
&\quad + 2\,\text{Im}\left[{C_V^R}C_T^*\right]\,I_7^{INT,RT} + 2\,\text{Im}\left[C_PC_T^*\right]\,I_7^{INT,PT} + 2\,\text{Im}\left[C_P{C_V^R}^*\right]\,I_7^{INT,PR}\,, \notag \\
I_{(8/9)} &= 2\,\text{Im}\left[{C_V^R}\left(1+{C_V^L}^*\right)\right]\,I_{(8/9)}^{INT,R}
\end{align}
In the SM these expressions encode the helicity and polarization structure of the decay amplitude. The helicity amplitudes, form-factor conventions, and complete coefficient functions are collected in Appendices~\ref{helamp} and~\ref{angcoeff}. For consistency with the angular-coefficient convention of Ref.~\cite{1}, we define 
\begin{equation*}
\hat{J}_i=\frac{J_i} {\mathcal{N}}
\end{equation*}
where $\mathcal{N}$ is the reference normalization constructed from partially integrated light-lepton angular coefficients and is fixed to $\mathcal{N}\simeq0.146$ in Ref.~\cite{1}. It is a fixed normalization convention rather than the total decay rate in the $\tau$ channel.
\begin{equation*}
\mathcal{N}=\frac{8}{9}\pi\sum_{a=1}^{4}\left( 3\bar{J}_{1c}^{a}+6\bar{J}_{1s}^{a}-\bar{J}_{2c}^{a}-2\bar{J}_{2s}^{a} \right)
\end{equation*}

Alternatively, using the relation between $J_i$
and $I_i$ given in Eq.~\eqref{eq:JI-map}, the
differential decay rate can be expressed as
\begin{align}
\frac{d\Gamma}{dw}
&=
\frac{8G_F^2\eta_{\rm EW}^2|V_{cb}|^2
m_{D^*}m_{B}^4}{9\pi^3}
\left(1-\frac{m_\ell^2}{q^2}\right)^2
\nonumber\\
&\quad\times
\left(6J_{1s}+3J_{1c}-2J_{2s}-J_{2c}\right).
\label{eq:rate-Ii}
\end{align}
This expression is equivalent to the differential
decay rate given in Eq.~(3.6) of Ref.~\cite{2}
after transforming from $q^2$ to $w$ and adopting
the same normalization conventions. For the
complete cascade decay, the differential rate
is multiplied by the branching fraction
$\mathcal{B}(D^*\to D\pi)$.
For the branching-fraction density, $d\mathcal B/dw=\tau_B\,d\Gamma/dw$ in natural units. If the numerical calculation is first performed in $q^2$, the transformation to $w$ requires
\begin{equation}
\left|\frac{dq^2}{dw}\right|=2m_Bm_{D^*}.
\end{equation}
The Jacobian is included in converting the differential branching fraction from $q^2$ to $w$. The normalized $\hat J_i$ and the ratio $R_{21s}$ are unaffected by a common overall rate normalization. In particular, the normalization cancels in $R_{21s}$, although form-factor and parametric uncertainties can remain. To systematically evaluate the impact of NP, our phenomenological analysis considers three distinct frameworks.\\
Scenario I: One-dimensional (1D) NP scenarios\\
Scenario II: Two-dimensional (2D) leptoquark-motivated WET scenarios\\
Scenario III: Two-dimensional (2D) WET scenarios containing $C_V^R$.\\
Table~\ref{NPcouplings} summarizes the benchmark best-fit values and the quoted $1\sigma$ and $2\sigma$ intervals used in the present numerical analysis. The benchmark points are those of the 2024 Fit-A analysis of Ref.~\cite{Yasmeen:2024PTEP}. The upper limit $\mathcal B(B_c\to\tau\bar\nu_\tau)<60\%$ used in that fit is a conservative lifetime bound. It is important to mention here that the coefficients in Table~\ref{NPcouplings} are quoted at $\Lambda_{\rm NP}=2\,\mathrm{TeV}$, whereas the decay amplitudes are evaluated at a scale of order $m_b$. Ref.~\cite{Yasmeen:2024PTEP} uses the evolution
\begin{align}
C_V^L(m_b)&=1.12\,C_V^L(2\,\mathrm{TeV}),\qquad
C_V^R(m_b)=1.07\,C_V^R(2\,\mathrm{TeV}),\nonumber\\
C_S^R(m_b)&=2.00\,C_S^R(2\,\mathrm{TeV}),\nonumber\\
\begin{pmatrix}C_S^L(m_b)\\ C_T(m_b)\end{pmatrix}
&=
\begin{pmatrix}1.91&-0.38\\0&0.89\end{pmatrix}
\begin{pmatrix}C_S^L(2\,\mathrm{TeV})\\ C_T(2\,\mathrm{TeV})\end{pmatrix}.
\label{eq:RGE}
\end{align}
Thus, matching-scale relations such as $C_S^L=\pm4C_T$ change under evolution and are imposed at $2\,\mathrm{TeV}$ before evolving the scalar and tensor coefficients with Eq.~\eqref{eq:RGE}.
\begin{table}[htbp]
  \centering
\setlength{\tabcolsep}{4pt}
\renewcommand{\arraystretch}{1.25}
\small
\resizebox{\textwidth}{!}{%
\begin{tabular}{|c|c|c|c|}
\toprule
\hline
\hline
\textbf{Scenario I (1D)} & \textbf{Best-Fit value} & \textbf{$1\sigma$ Interval} & \textbf{$2\sigma$ Interval} \\ \hline\hline
\midrule
$C_S^L$ & $0.07$ & $(0.03, 0.11)$ & $(-0.004, 0.13)$ \\ \hline
$C_S^R$ & $0.07$ & $(0.04, 0.10)$ & $(0.01, 0.12)$ \\ \hline
$C_V^L$ & $0.06$ & $(0.03, 0.08)$ & $(0.02, 0.09)$ \\ \hline
$C_V^R$ & $-0.04$ & $(-0.07, -0.01)$ & $(-0.09, 0.01)$ \\ \hline
$C_S^L = 4C_T$ & $0.009$ & $(-0.04, 0.05)$ & $(-0.08, 0.08)$ \\ \hline\hline
\midrule
\textbf{Scenario II (2D)} & \textbf{Best-Fit} & \textbf{$1\sigma$ Interval} & \textbf{$2\sigma$ Interval} \\ \hline\hline
\midrule
$(C_V^L, C_S^L = -4C_T)$ & $(0.05, 0.003)$ & \shortstack{$(0.04, 0.07) \in C_V^L$ \\ $(-0.02, 0.04) \in C_S^L$} & \shortstack{$(0.01, 0.09) \in C_V^L$ \\ $(-0.05, 0.05) \in C_S^L$} \\ \hline
$(C_S^L, C_S^R)$ & \shortstack{$(-0.65, -0.17)$ \\ $(-0.21, 0.25)$} & \shortstack{$(-0.25, -0.16) \in C_S^L$ \\ $(0.20, 0.27) \in C_S^R$} & \shortstack{$(-0.27, -0.14) \in C_S^L$ \\ $(0.18, 0.28) \in C_S^R$} \\ \hline
$(C_V^L, C_S^R)$ & $(0.05, 0.01)$ & \shortstack{$(0.03, 0.07) \in C_V^L$ \\ $(-0.02, 0.05) \in C_S^R$} & \shortstack{$(0.01, 0.08) \in C_V^L$ \\ $(-0.05, 0.07) \in C_S^R$} \\ \hline
$(\text{Re}[C_S^L = 4C_T], \text{Im}[C_S^L = 4C_T])$ & $(-0.04, \pm 0.28)$ & \shortstack{$(-0.08, 0.02) \in \text{Re}\,C_S^L$ \\ $(-0.32, 0.32) \in \text{Im}\,C_S^L$} & \shortstack{$(-0.11, 0.04) \in \text{Re}\,C_S^L$ \\ $(-0.35, 0.35) \in \text{Im}\,C_S^L$} \\\hline \hline
\midrule
\textbf{Scenario III (2D)} &\textbf{Best-Fit} & \textbf{$1\sigma$ Interval} & \textbf{$2\sigma$ Interval} \\ \hline\hline
\midrule
$\left(C_V^L, C_V^R\right)$& $(-0.89, -0.99)$ & \shortstack{$(-0.93, -0.86) \in C_V^L$ \\ $(-1.01, -0.96) \in C_V^R$} & \shortstack{$(-0.95, -0.84) \in C_V^L$ \\ $(-1.03, -0.95) \in C_V^R$} \\ \hline
$\left(C_S^L, C_V^R\right)$& $(0.09, -0.07)$ & \shortstack{$(-0.10, -0.03) \in C_V^R$ \\ $(0.05, 0.13) \in C_S^L$} & \shortstack{$(-0.13, -0.01) \in C_V^R$ \\ $(0.02, 0.15) \in C_S^L$} \\ \hline
$\left(C_S^R, C_V^R\right)$& $(0.08, -0.05)$ & \shortstack{$(0.04, 0.11) \in C_S^R$ \\ $(-0.08, -0.01) \in C_V^R$} & \shortstack{$(0.02, 0.13) \in C_S^R$ \\ $(-0.11,0.01) \in C_V^R$} \\ \hline
$\left(C_V^R, C_S^L = 4C_T\right)$& $(-0.17, 0.17)$ & \shortstack{$(-0.20, -0.13) \in C_V^R$ \\ $(0.12, 0.19) \in C_S^L$} & \shortstack{$(-0.22, -0.11) \in C_V^R$ \\ $(0.09, 0.22) \in C_S^L$} \\ \hline\hline
\bottomrule
\end{tabular}
}%
\caption{Benchmark best-fit values and quoted $1\sigma$ and $2\sigma$ intervals used in this work, all given at $\Lambda_{\rm NP}=2\,\mathrm{TeV}$. For Scenarios~I and II, the intervals are those tabulated in Table~4 of Ref.~\cite{Yasmeen:2024PTEP}. For Scenario~III, the best-fit points are tabulated in Table~5 of Ref.~\cite{Yasmeen:2024PTEP}, whereas the intervals give the coordinate projections of the allowed regions used in the present analysis. The $(C_S^L,C_S^R)$ row contains two disconnected best-fit solutions. Scenario~III contains phenomenological WET benchmarks with $C_V^R$ and should not be interpreted as a minimal lepton-nonuniversal dimension-six SMEFT realization.}
\label{NPcouplings}
\end{table} 
\section{Phenomenological impact on differential and binned distributions}\label{NP}
\begin{figure}[htbp]
\centering
\includegraphics[width=\textwidth]{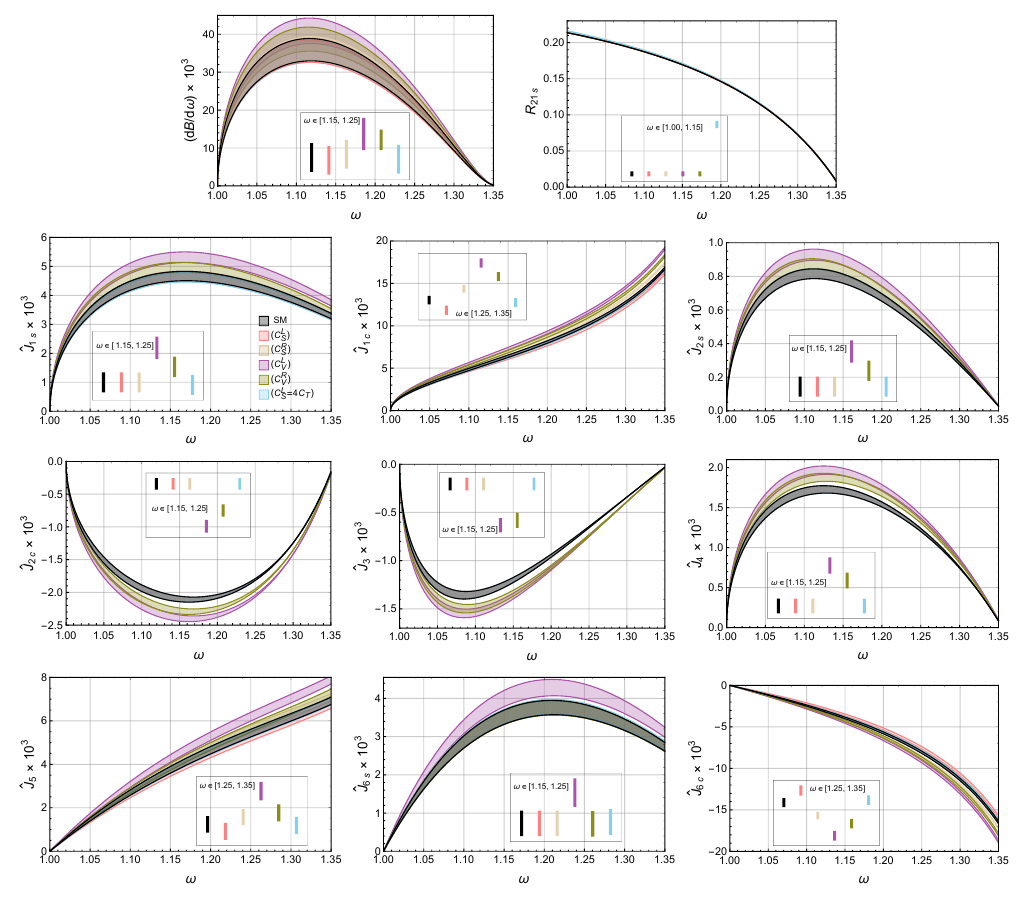}
\caption{Continuous recoil dependence of the differential branching fraction $d\mathcal B/dw$, the ratio $R_{21s}$, and the normalized coefficients $\hat J_{1s,1c,2s,2c,3,4,5,6s,6c}$ for $B^-\to D^{*0}(\to D\pi)\tau^-\bar\nu_\tau$ in the SM and the 1D NP scenarios. Insets show recoil-window averages at the best-fit points.}
\label{1DPLOTS}
\end{figure}

\noindent In this section, we discuss the NP sensitivity of the angular observables using the benchmark WCs given in Table~\ref{NPcouplings}. For this purpose, we first consider their continuous recoil dependence, then their values in three $w$ bins, and finally selected correlations among the observables. The contributions of the NP operators are evaluated in terms of the low-energy WCs defined through the evolution in Eq.~\eqref{eq:RGE}.\\
\textbf{Scenario I:}\\
\noindent The five 1D NP scenarios listed in Table~\ref{NPcouplings} are shown in Fig.~\ref{1DPLOTS}. The distributions are evaluated at the quoted best-fit values of the WCs, while the bands contain the hadronic form-factor uncertainties used in the numerical analysis. The SM is shown in black. The pink, tan, light-purple, olive-green, and light-blue bands correspond to $C_S^L$, $C_S^R$, $C_V^L$, $C_V^R$, and $C_S^L=4C_T$, respectively.\\

\begin{figure}[htbp]
\centering
\includegraphics[width=15cm,height=5cm]{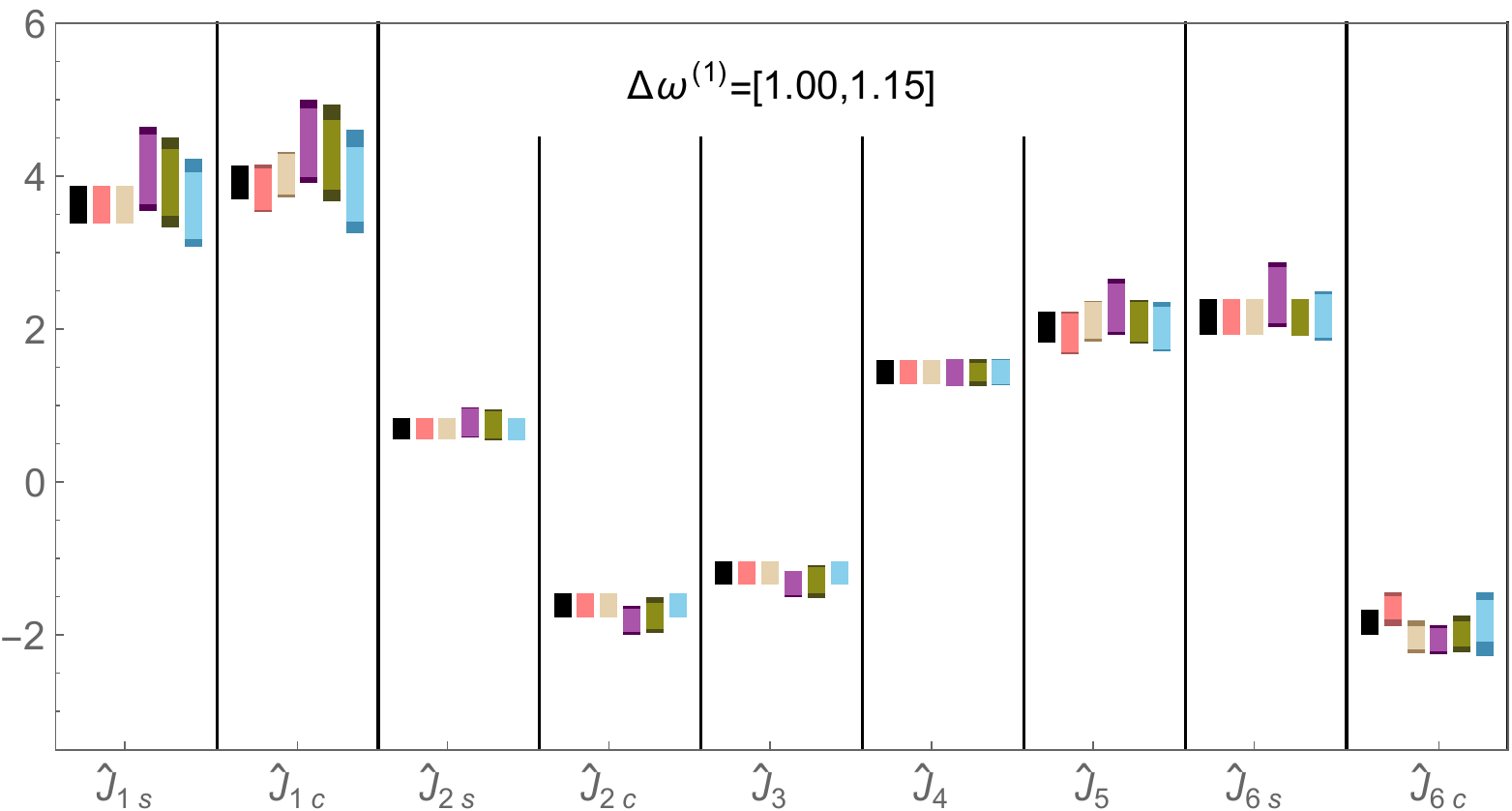}
\includegraphics[width=15cm,height=5cm]{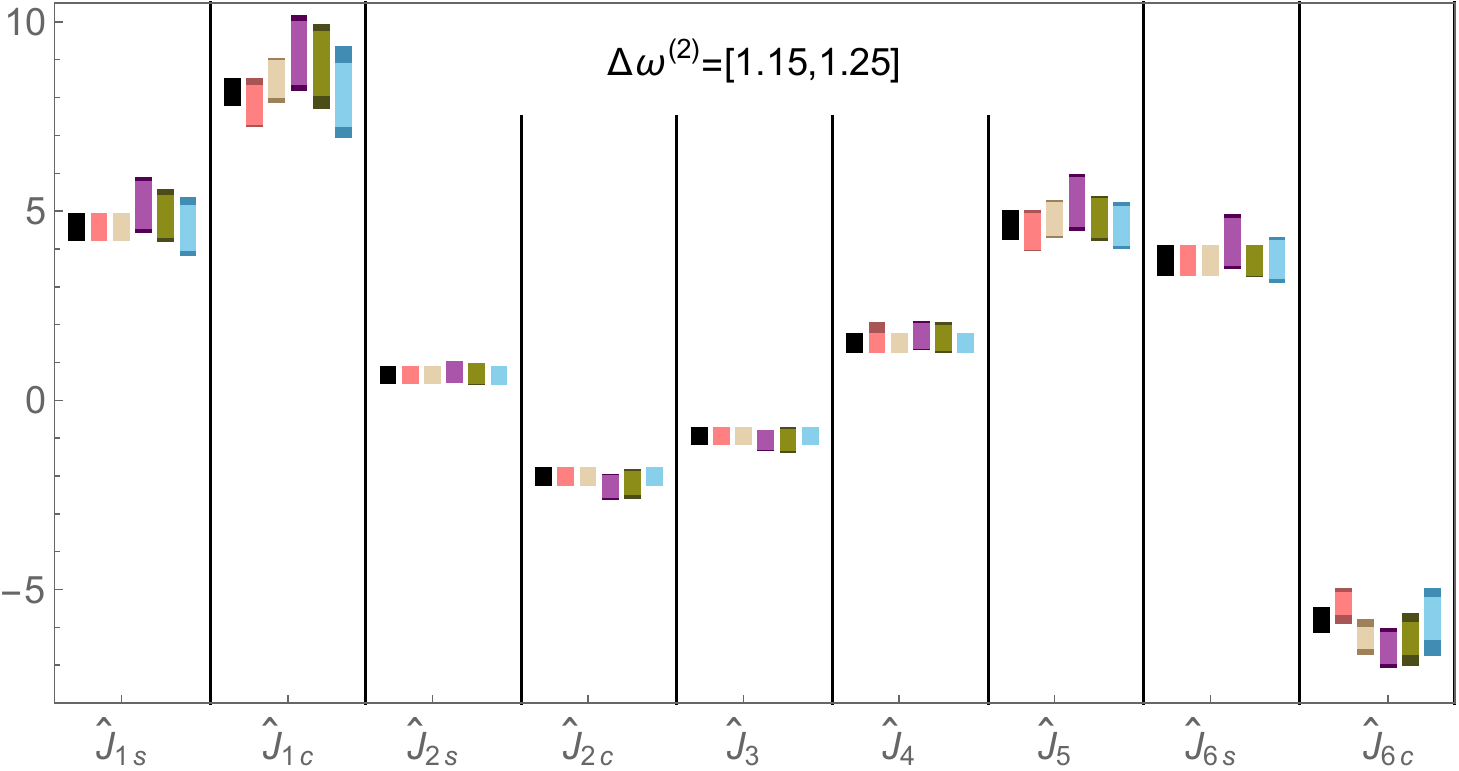}
 \includegraphics[width=15cm,height=5cm]{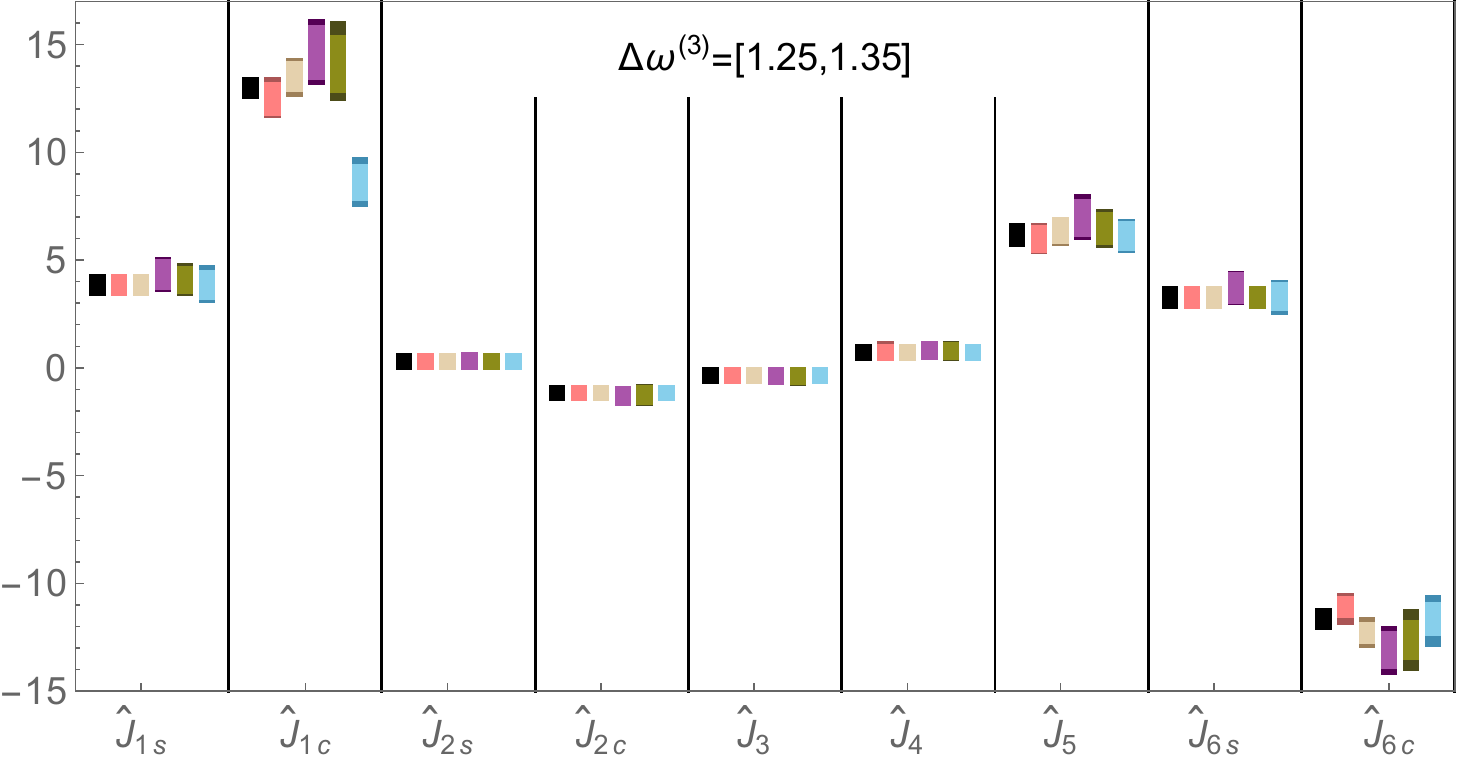}
\caption{Bin-averaged normalized angular coefficients $\hat J_i\times10^3$ for $B^-\to D^{*0}(\to D\pi)\tau^-\bar\nu_\tau$ in the three recoil bins. Black denotes the SM; colored bars denote the 1D NP benchmarks. Light (dark) shading indicates the quoted $1\sigma$ ($2\sigma$) WC ranges.}
\label{1Dbinwise}
\end{figure}

\noindent It can be seen from Fig.~\ref{1DPLOTS} that the vector benchmarks give the largest changes in the absolute-rate curve over a sizeable part of the recoil range, whereas the scalar-only cases remain much closer to the SM band. For $R_{21s}$, the analytic coefficient functions show that $I_{1s}$ and $I_{2s}$ do not depend on the pseudoscalar contribution. Moreover, for $C_T=0$ their ratio is independent of the form factors and is insensitive to $C_V^L$ and $C_V^R$ in the operator convention of Ref.~\cite{1}. Consequently, a tensor contribution produces the characteristic change in this ratio. This special cancellation does not imply that every experimentally constructed version of $R_{21s}$ is free from all parametric or binning uncertainties.\\
For the normalized coefficients $\hat J_i$, the vector benchmarks generally produce the largest shifts among the 1D cases. We also observe that the most sensitive recoil window is not the same for all observables. Some coefficients are best separated in the intermediate recoil region, while others show a larger separation near the upper end of the allowed $w$ range. The full-range recoil averages are listed in Table~\ref{II}.\\
For the bin-wise analysis, we divide the recoil region into $\Delta w^{(1)}=[1.00,1.15]$, $\Delta w^{(2)}=[1.15,1.25]$, and $\Delta w^{(3)}=[1.25,1.35]$. The corresponding bin averages are shown in Fig.~\ref{1Dbinwise}. The light and dark shades represent the quoted $1\sigma$ and $2\sigma$ WC ranges, respectively. It can be seen that the binned results make the recoil dependence of the NP sensitivity more transparent and confirm that no single bin is optimal for all coefficients. 

\begin{figure}[htbp]
\centering
\includegraphics[width=4cm,height=3.5cm]{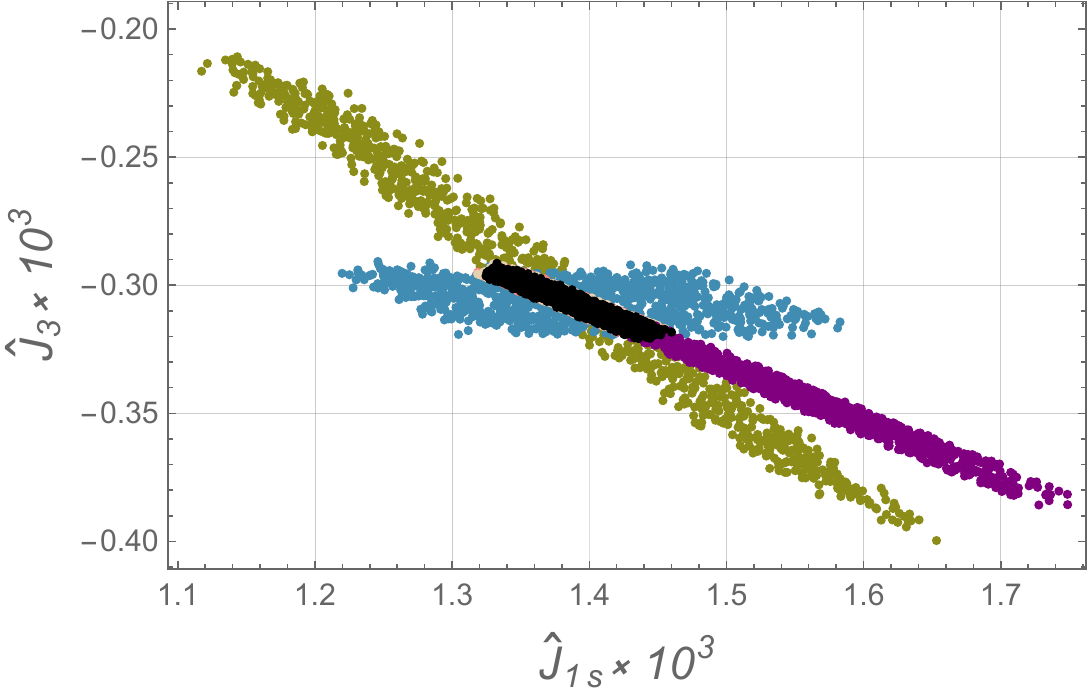}
\includegraphics[width=4cm,height=3.5cm]{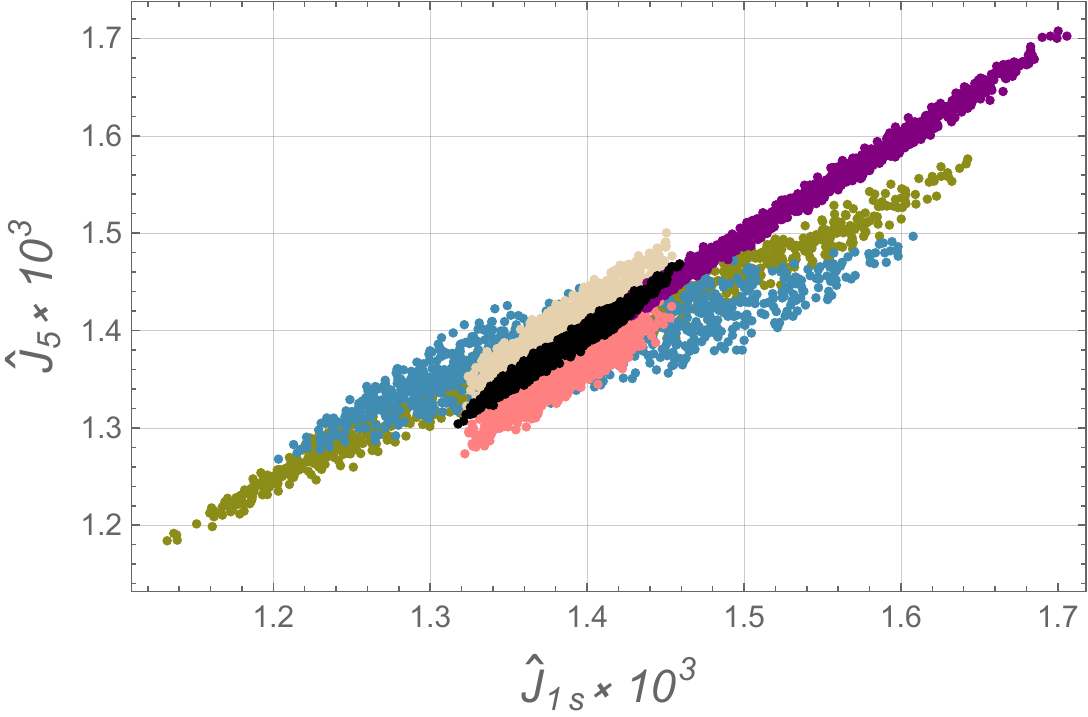}
\includegraphics[width=4cm,height=3.5cm]{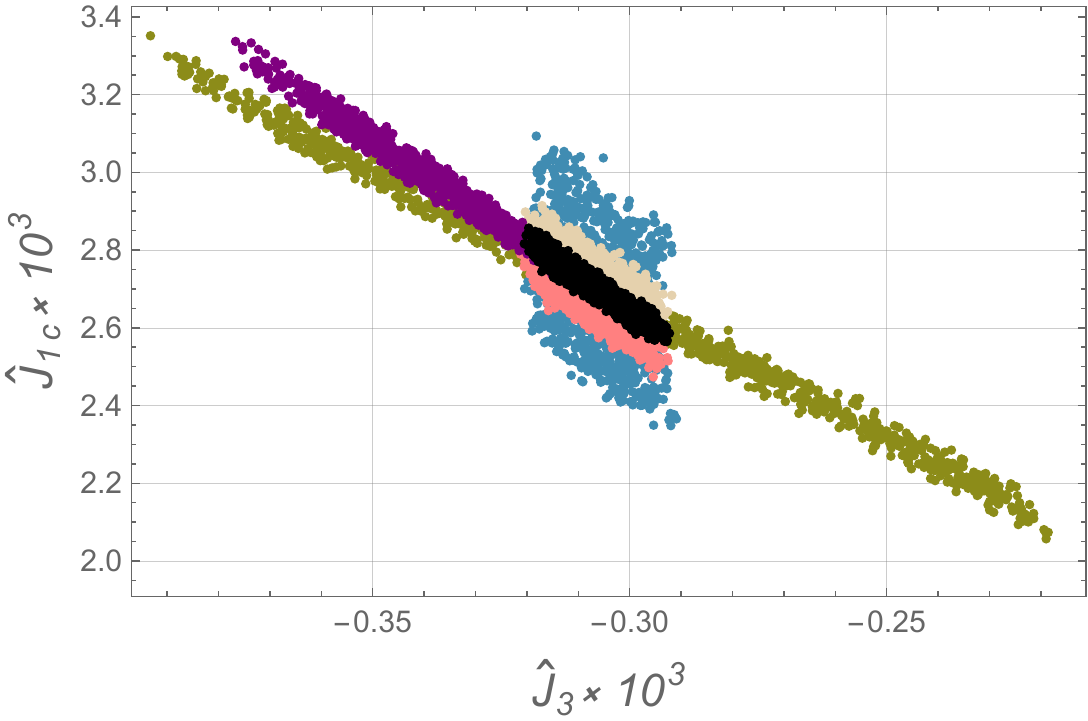}
\includegraphics[width=4cm,height=3.5cm]{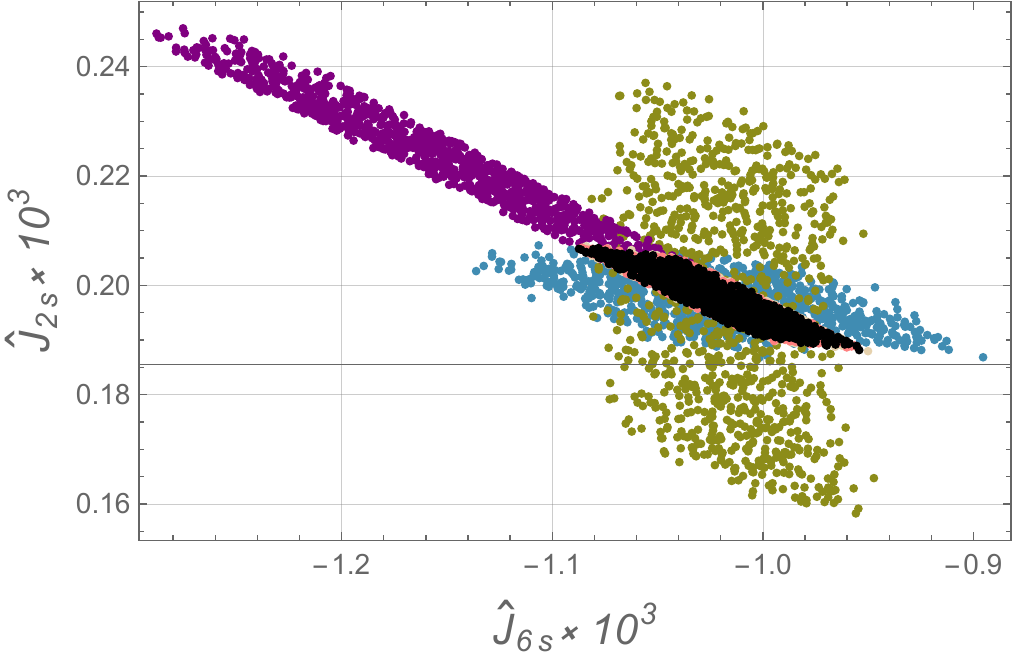}\\
\includegraphics[width=4cm,height=3.5cm]{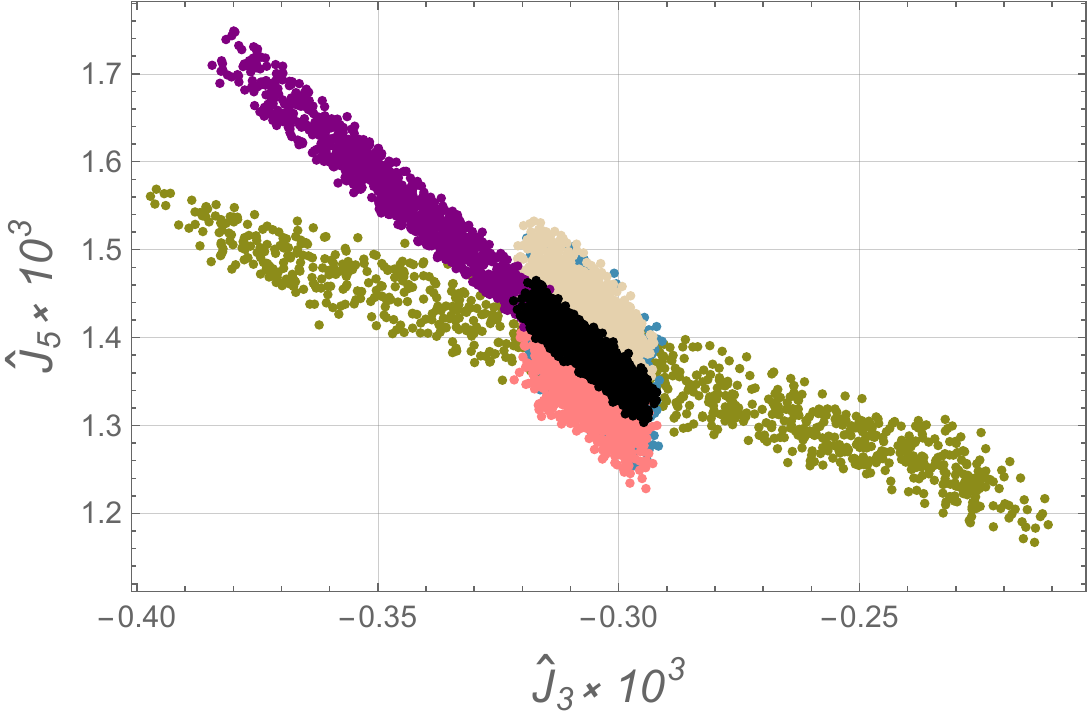}
\includegraphics[width=4cm,height=3.5cm]{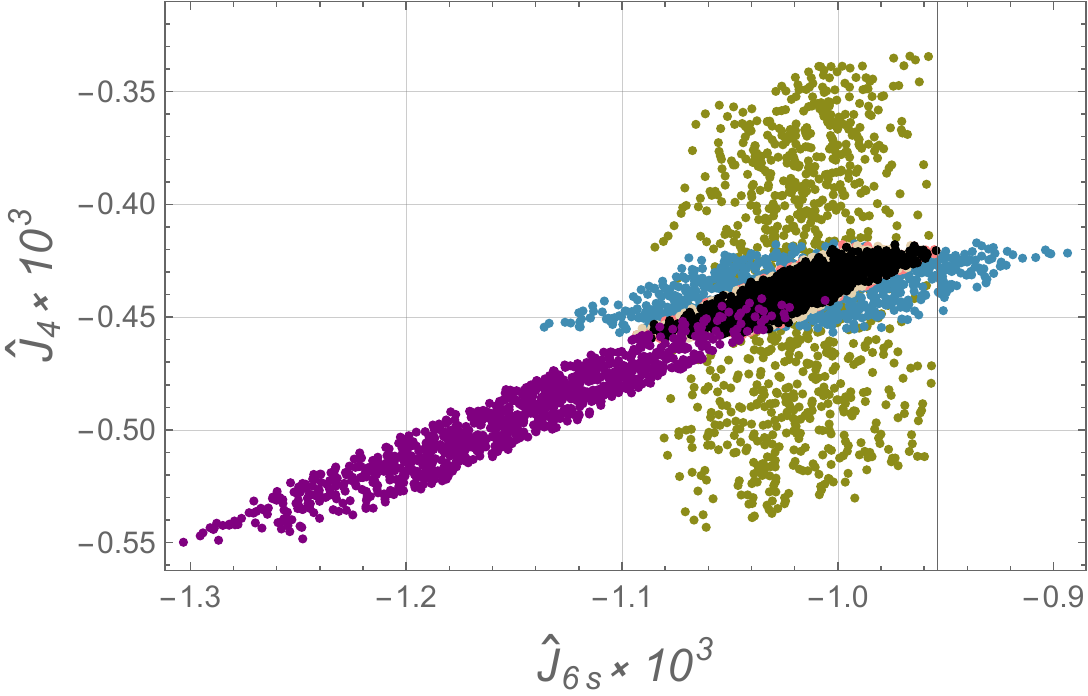}
\includegraphics[width=4cm,height=3.5cm]{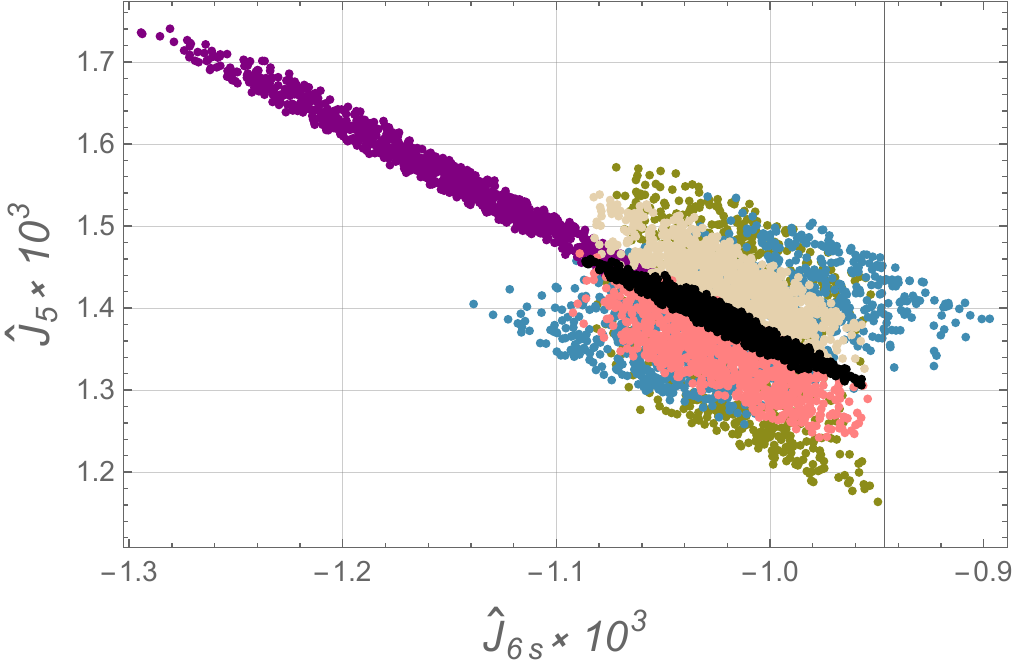} 
\includegraphics[width=4cm,height=3.5cm]{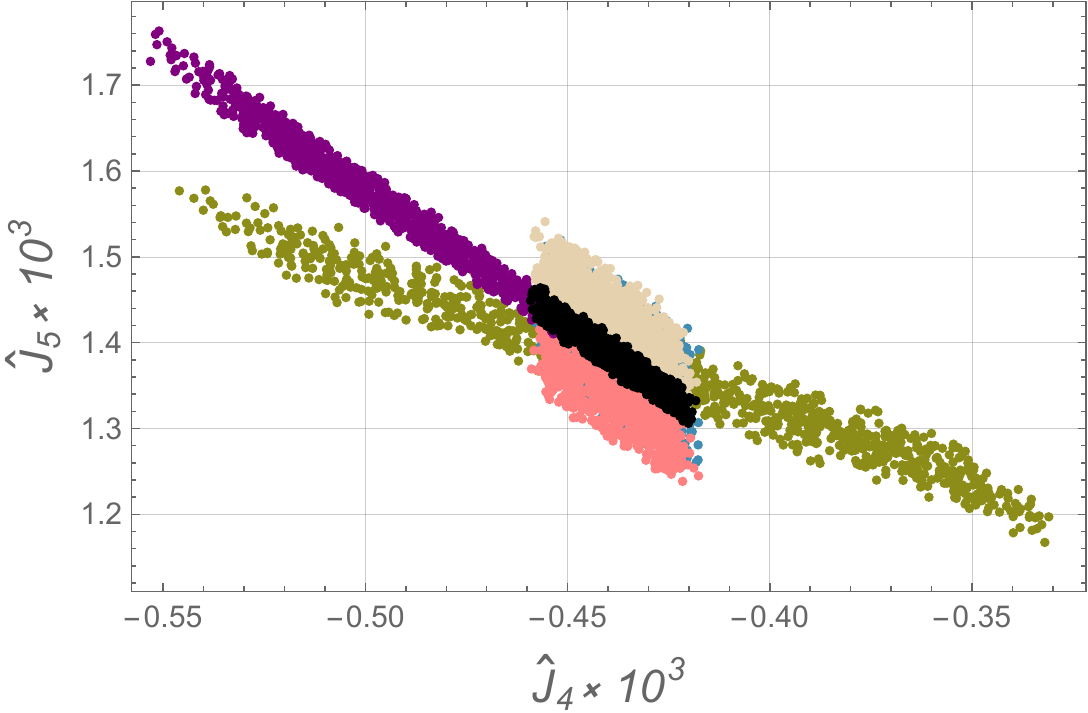}
\caption{Selected correlations among normalized angular observables in the 1D NP scenarios.}
\label{1Dcor}
\end{figure}

\begin{figure}[htbp]
\centering
\includegraphics[width=\textwidth]{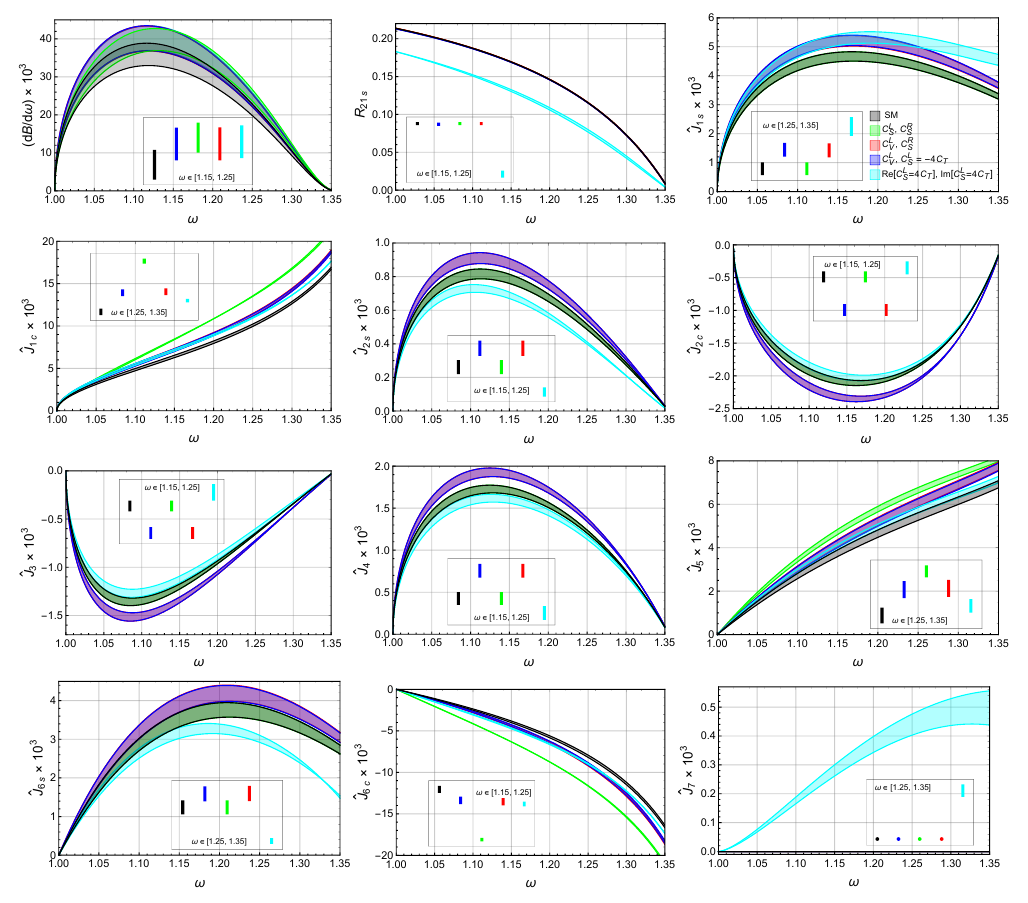}
\caption{Continuous recoil dependence for the 2D scenarios without $C_V^R$. The complex scalar--tensor benchmark is the only scenario displayed here that generates a nonzero $\hat J_7$.}
\label{2DPLOTS}
\end{figure}

\begin{figure}[htbp]
\centering
\includegraphics[width=15cm,height=5cm]{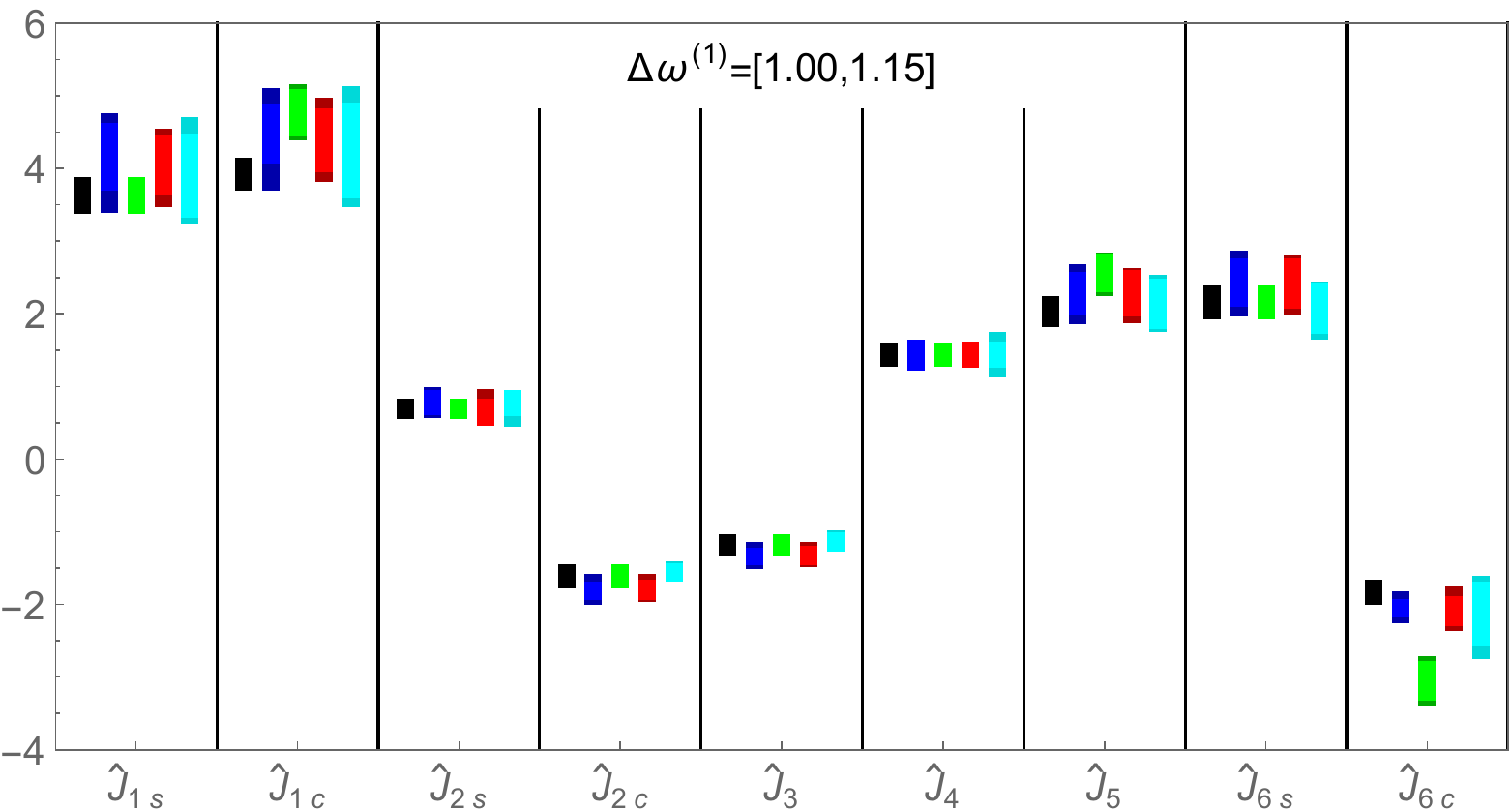}
\includegraphics[width=15cm,height=5cm]{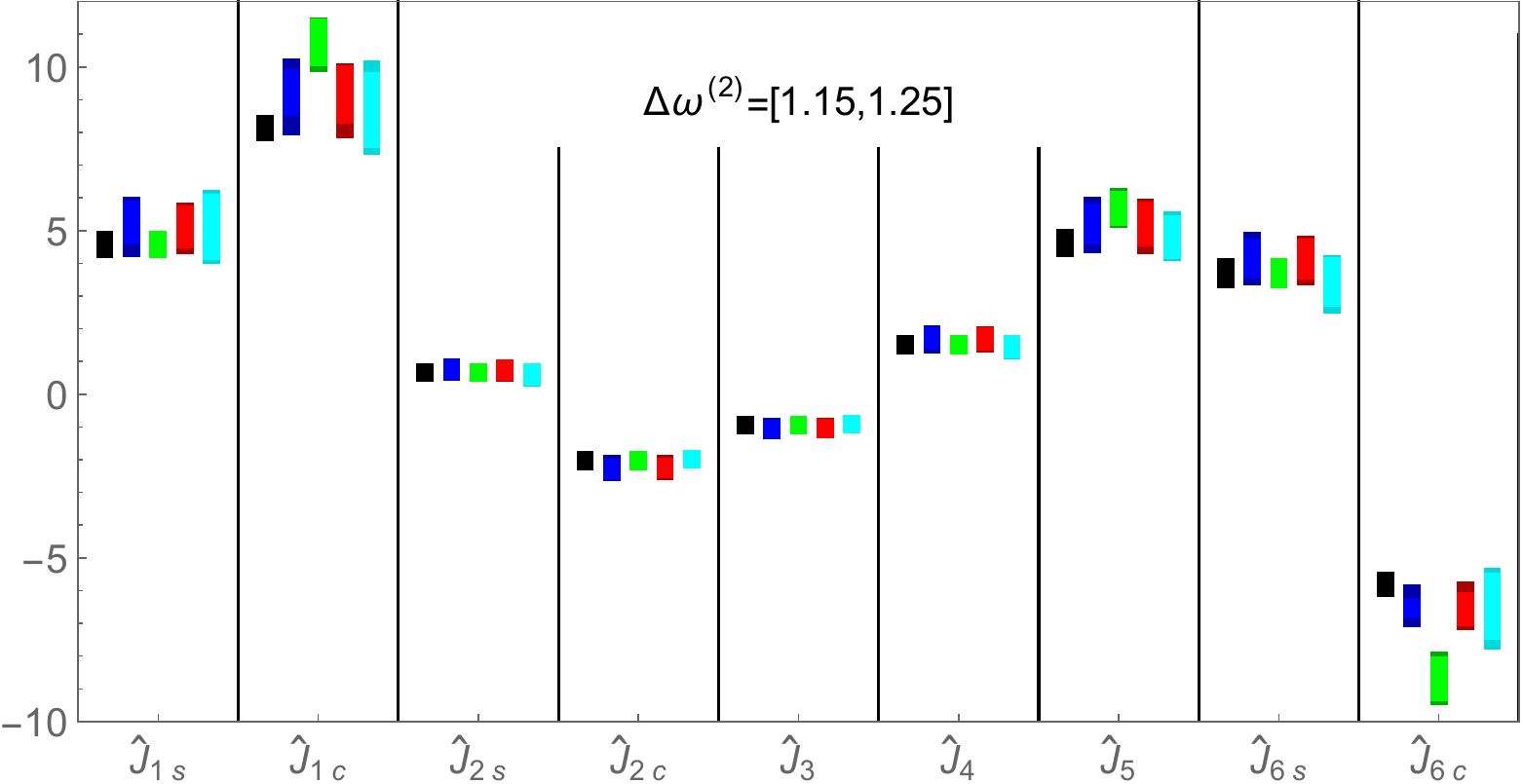}
\includegraphics[width=15cm,height=5cm]{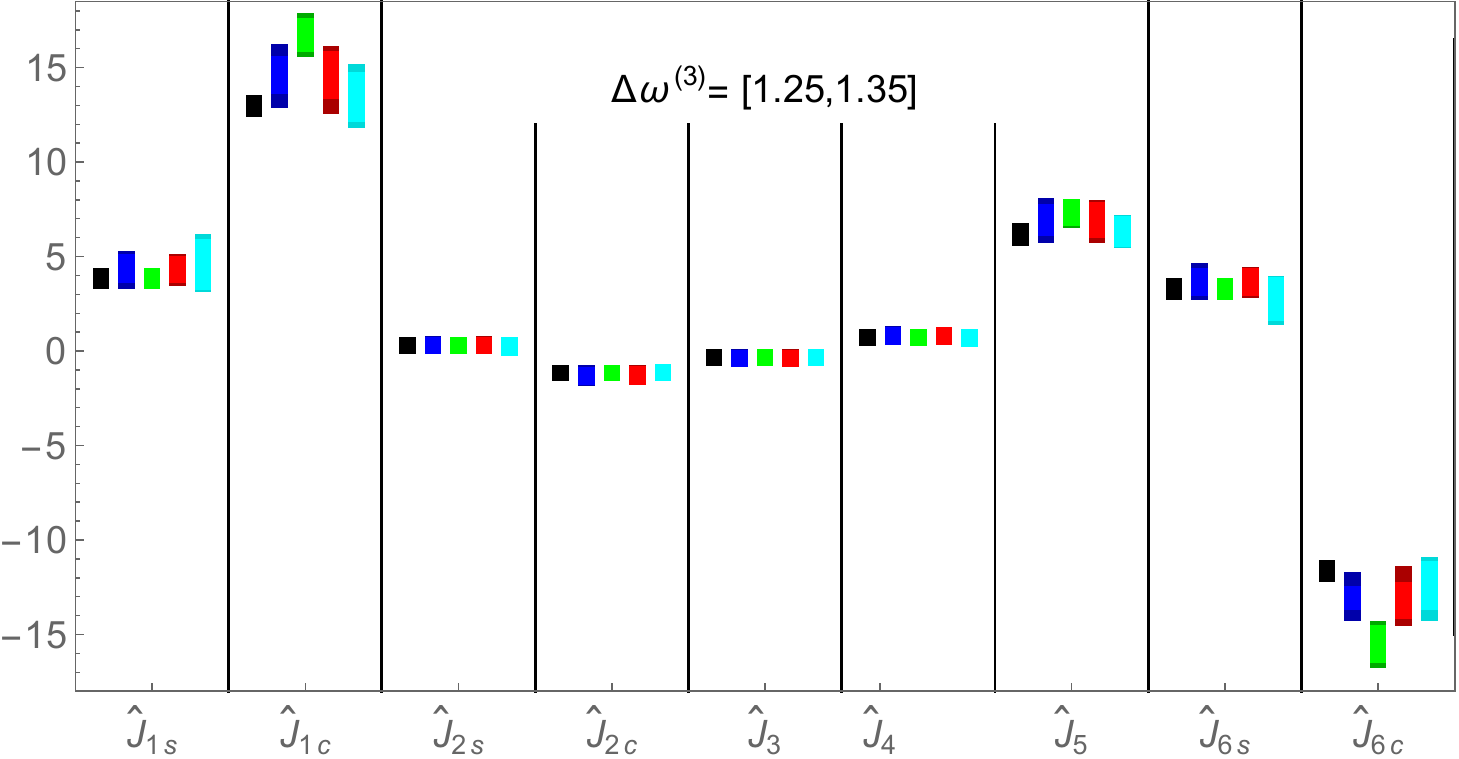}
\caption{Bin-averaged $\hat J_i\times10^3$ for the 2D NP benchmarks without $C_V^R$ in the three recoil bins. Black denotes the SM; light (dark) shading indicates the quoted $1\sigma$ ($2\sigma$) WC ranges.}
\label{2Dbarbinwise}
\end{figure}

\begin{table}[htbp]
  \centering
\setlength{\tabcolsep}{4pt}
\renewcommand{\arraystretch}{1.25}
\small
		\resizebox{\textwidth}{!}{%
\begin{tabular}{|c|c|c|c|c|c|c|}
			\hline
			Observable 
			& SM 
			& $C_{S}^{L}$ 
			& $C_{S}^{R}$ 
			& $C_{V}^{L}$ 
			& $C_{V}^{R}$ 
			& $C_{S}^{L}=4C_{T}$ \\ 
			\hline

$\frac{d\mathcal{B}}{dw} \times 10^{3}$
            & $24.139^{+1.965}_{-1.860}$
		      & $23.826^{+1.960}_{-1.855}$ 
		      & $24.495^{+1.969}_{-1.863}$
		      & $27.492^{+2.238}_{-2.118}$
		      & $26.016^{+2.106}_{-1.994}$
		  & $23.868^{+1.956}_{-1.850}$\\ \hline

$\hat J_{1s}\times10^{3}$ 
			& $3.963^{+0.135}_{-0.133}$ 
			& $3.963^{+0.135}_{-0.133}$ 
			& $3.963^{+0.135}_{-0.133}$ 
			& $4.513^{+0.154}_{-0.152}$ 
			& $4.220^{+0.140}_{-0.138}$ 
			& $3.922^{+0.136}_{-0.134}$ \\ \hline
			
$\hat J_{1c}\times10^{3}$ 
			& $7.717^{+0.124}_{-0.128}$ 
			& $7.448^{+0.134}_{-0.139}$ 
			& $8.018^{+0.112}_{-0.115}$ 
			& $8.789^{+0.142}_{-0.146}$ 
			& $8.391^{+0.135}_{-0.139}$ 
			& $7.628^{+0.129}_{-0.133}$ \\ \hline
			
$\hat J_{2s}\times10^{3}$ 
			& $0.565^{+0.019}_{-0.019}$ 
			& $0.565^{+0.019}_{-0.019}$ 
			& $0.565^{+0.019}_{-0.019}$ 
			& $0.643^{+0.022}_{-0.022}$ 
			& $0.603^{+0.020}_{-0.020}$ 
			& $0.565^{+0.019}_{-0.019}$ \\ \hline
			
$\hat J_{2c}\times10^{3}$ 
			& $-1.600^{+0.028}_{-0.027}$ 
			& $-1.600^{+0.028}_{-0.027}$ 
			& $-1.600^{+0.028}_{-0.028}$ 
			& $-1.822^{+0.032}_{-0.031}$ 
			& $-1.740^{+0.030}_{-0.030}$ 
			& $-1.600^{+0.028}_{-0.027}$ \\ \hline
			
$\hat J_{3}\times10^{3}$ 
			& $-0.876^{+0.020}_{-0.020}$ 
			& $-0.876^{+0.020}_{-0.020}$ 
			& $-0.876^{+0.019}_{-0.020}$ 
			& $-0.997^{+0.023}_{-0.022}$ 
			& $-0.974^{+0.023}_{-0.023}$ 
			& $-0.875^{+0.020}_{-0.020}$ \\ \hline
			
$\hat J_{4}\times10^{3}$ 
			& $1.253^{+0.029}_{-0.030}$ 
			& $1.253^{+0.029}_{-0.030}$ 
			& $1.253^{+0.029}_{-0.030}$ 
			& $1.428^{+0.033}_{-0.034}$ 
			& $1.363^{+0.032}_{-0.032}$ 
			& $1.253^{+0.029}_{-0.030}$ \\ \hline
			
$\hat J_{5}\times10^{3}$ 
			& $3.955^{+0.137}_{-0.136}$ 
			& $3.821^{+0.142}_{-0.142}$ 
			& $4.095^{+0.132}_{-0.139}$ 
			& $4.504^{+0.156}_{-0.155}$ 
			& $3.980^{+0.141}_{-0.140}$ 
			& $3.932^{+0.141}_{-0.139}$ \\ \hline
			
$\hat J_{6s}\times10^{3}$ 
			& $2.917^{+0.149}_{-0.145}$ 
			& $2.917^{+0.149}_{-0.145}$ 
			& $2.917^{+0.149}_{-0.145}$ 
			& $3.322^{+0.170}_{-0.166}$ 
			& $2.911^{+0.149}_{-0.145}$ 
			& $2.936^{+0.153}_{-0.149}$ \\ \hline
			
$\hat J_{6c}\times10^{3}$ 
			& $-5.775^{+0.101}_{-0.098}$ 
			& $-5.397^{+0.120}_{-0.115}$ 
			& $-6.172^{+0.082}_{-0.081}$ 
			& $-6.578^{+0.115}_{-0.112}$ 
			& $-6.280^{+0.110}_{-0.107}$ 
			& $-5.692^{+0.106}_{-0.103}$ \\ \hline

$R_{21s}$ 
		& $0.144^{+0.000}_{-0.000}$ 
	& $0.144^{+0.000}_{-0.000}$  
		& $0.144^{+0.000}_{-0.000}$  
		& $0.144^{+0.000}_{-0.000}$ 
		& $0.144^{+0.000}_{-0.000}$ 
		& $0.146^{+0.000}_{-0.000}$  \\ \hline
\end{tabular}
}%
\caption{Recoil-averaged theoretical predictions over the allowed $w$ region for the 1D NP benchmarks, evaluated at their quoted best-fit points and compared with the SM.}
\label{II}
\end{table}
\noindent Figure~\ref{1Dcor} shows selected correlations between pairs of angular observables over the full recoil region. The color coding is the same as in Fig.~\ref{1DPLOTS}. These plots show that different NP benchmarks can follow different trajectories in the observable plane. However, a quantitative statement about the discrimination power will require the experimental covariance matrix and a likelihood analysis.
\newpage
\textbf{Scenario II}:\\
Figure~\ref{2DPLOTS} shows the $w$ dependence for the 2D benchmarks without $C_V^R$: $(C_S^L,C_S^R)$, $(C_V^L,C_S^R)$, $(C_V^L,C_S^L=-4C_T)$, and the complex scalar--tensor scenario $(\mathrm{Re}[C_S^L=4C_T],\mathrm{Im}[C_S^L=4C_T])$. The SM is presented in black color whereas $(C_S^L,\,C_S^R)$, $(C_V^L,\,C_S^R)$, $(C_V^L,\,C_S^L=-4C_T)$, and $(\mathrm{Re}[C_S^L=4C_T],\,\mathrm{Im}[C_S^L=4C_T])$ couplings are represented by the green, red, blue, and cyan bands, respectively. One can see that the complex scalar--tensor benchmark produces a particularly clear change in $R_{21s}$ and in $\hat J_{1s}$, $\hat J_{2s}$, $\hat J_{6s}$, and $\hat J_7$. 
The coefficient $\hat J_7$ vanishes in the SM for the assumptions used here and is generated by imaginary interference terms in the complex coupling. It is therefore a useful probe of complex WCs. It is important to mention here that a nonzero $\hat J_7$ alone is not sufficient to establish CP violation; this requires comparison with the CP-conjugate angular distribution and control of absorptive phases \cite{Duraisamy:2013cp}. The recoil-averaged values are given in Table~\ref{III}, while Fig.~\ref{2Dbarbinwise} shows the three-bin comparison. 

\begin{figure}[htbp]
\centering
 \includegraphics[width=4cm,height=3.5cm]{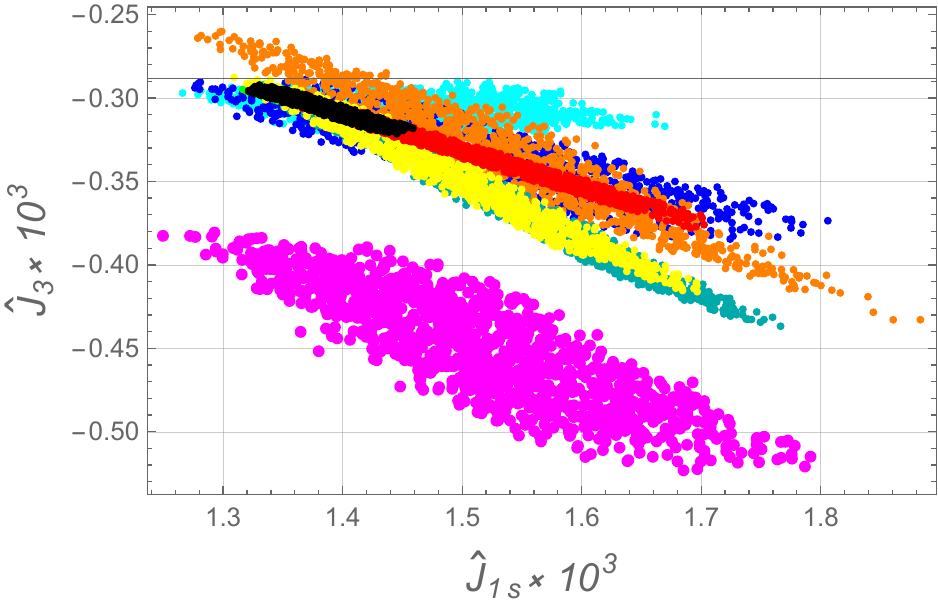}
     \includegraphics[width=4cm,height=3.5cm]{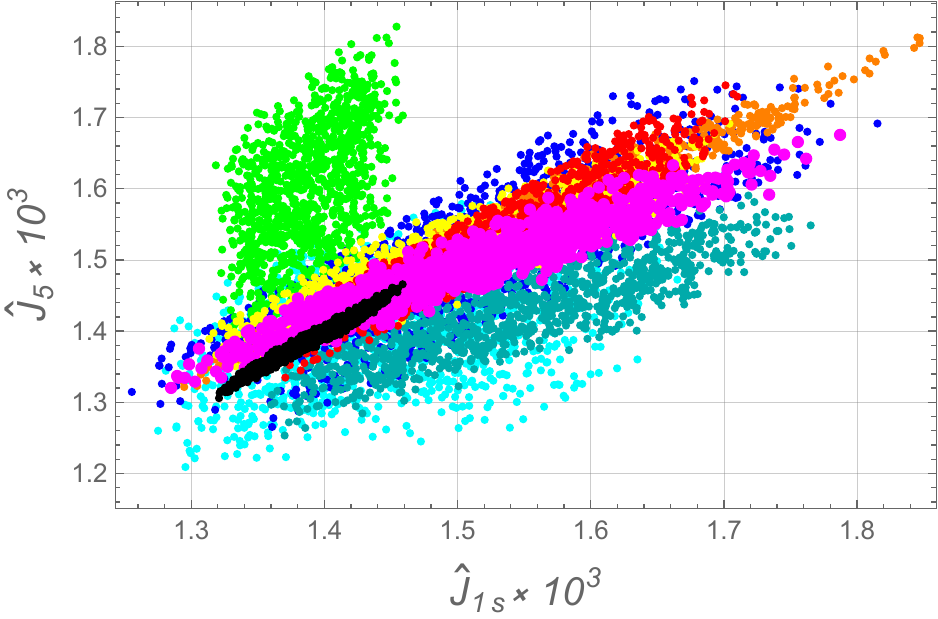}
     \includegraphics[width=4cm,height=3.5cm]{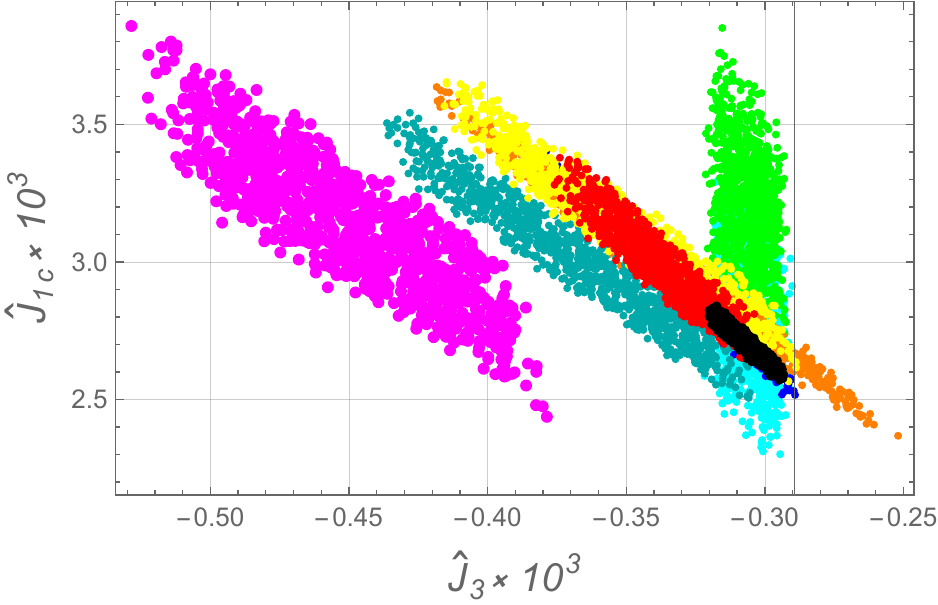}
      \includegraphics[width=4cm,height=3.5cm]{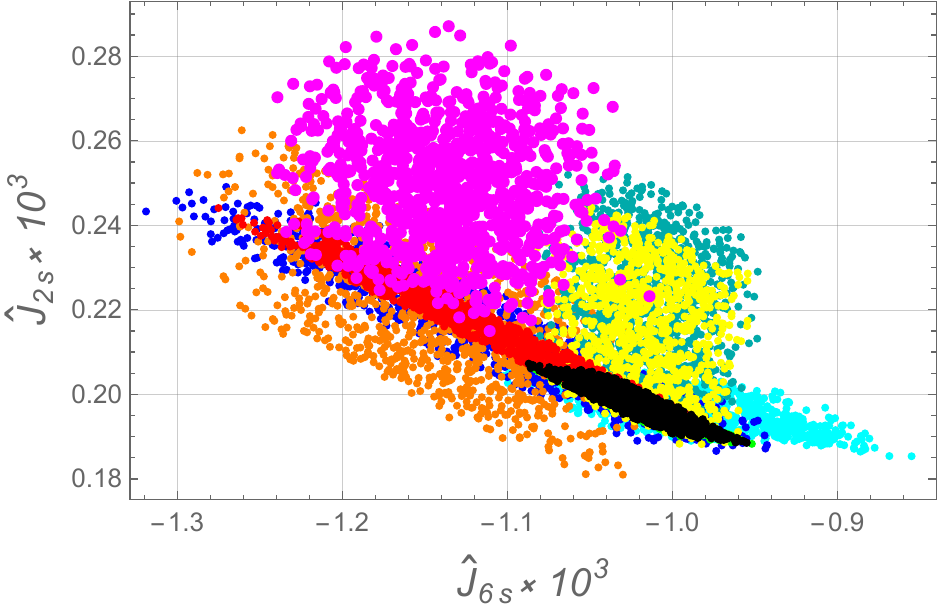}\\
      \includegraphics[width=4cm,height=3.5cm]{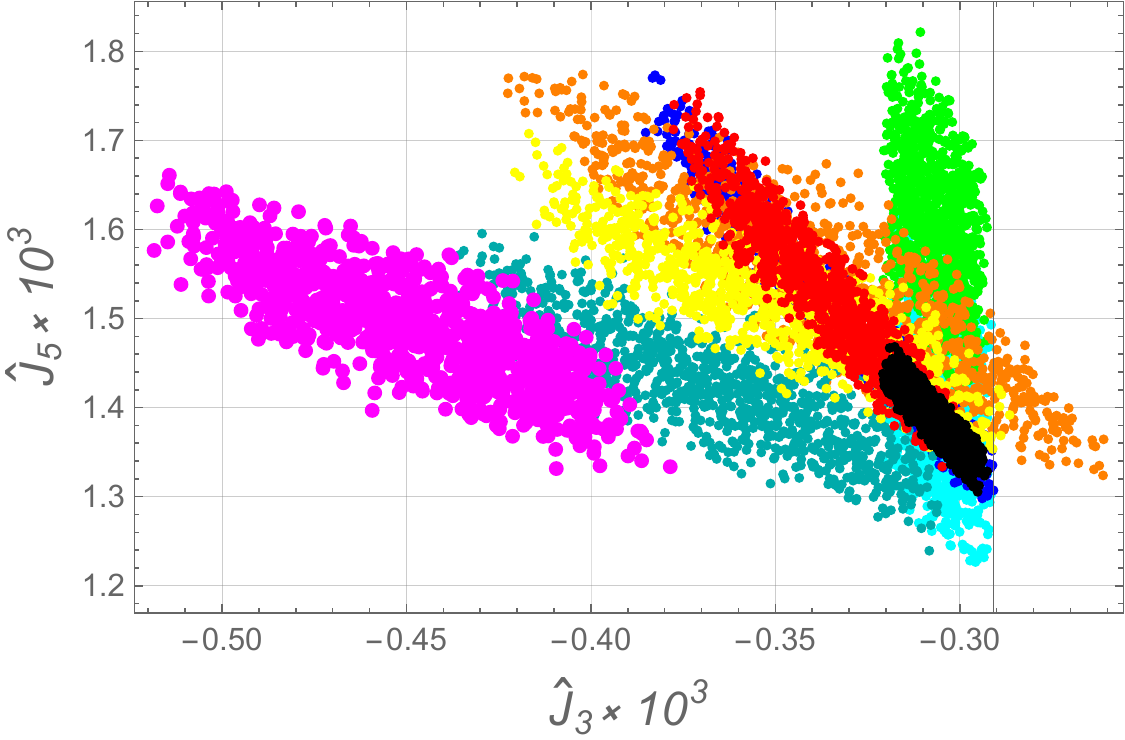}
	\includegraphics[width=4cm,height=3.5cm]{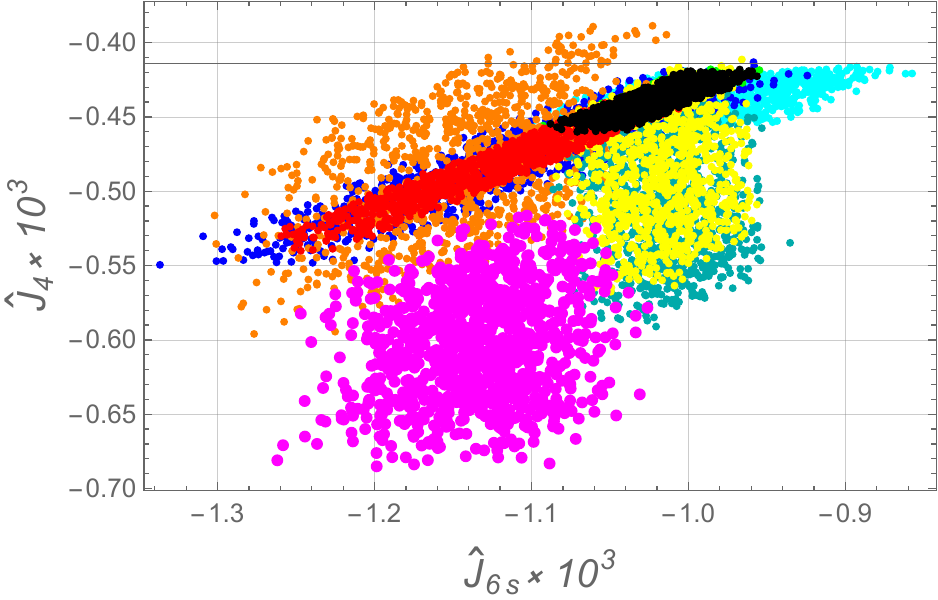}
	\includegraphics[width=4cm,height=3.5cm]{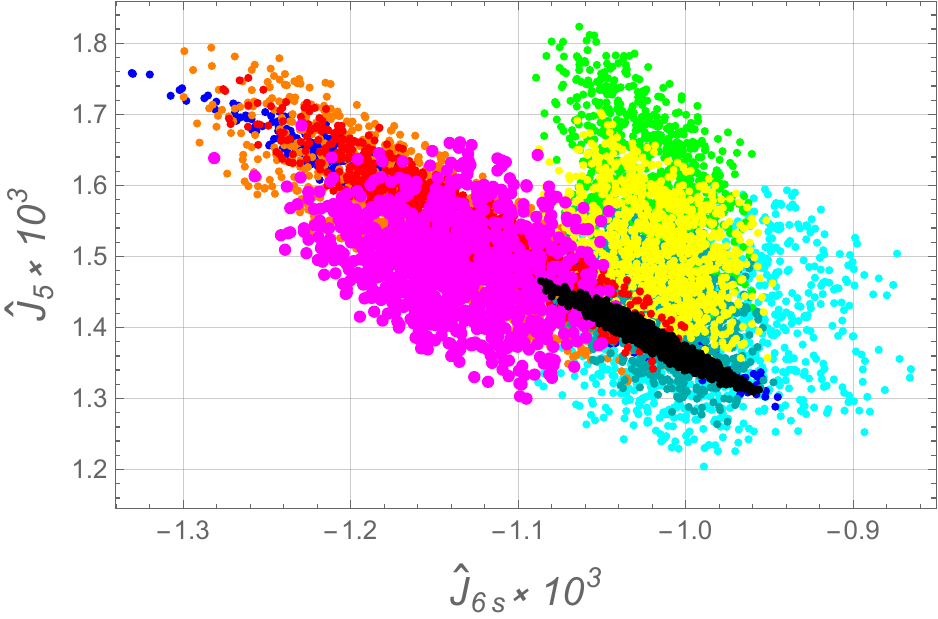} 
     \includegraphics[width=4cm,height=3.5cm]{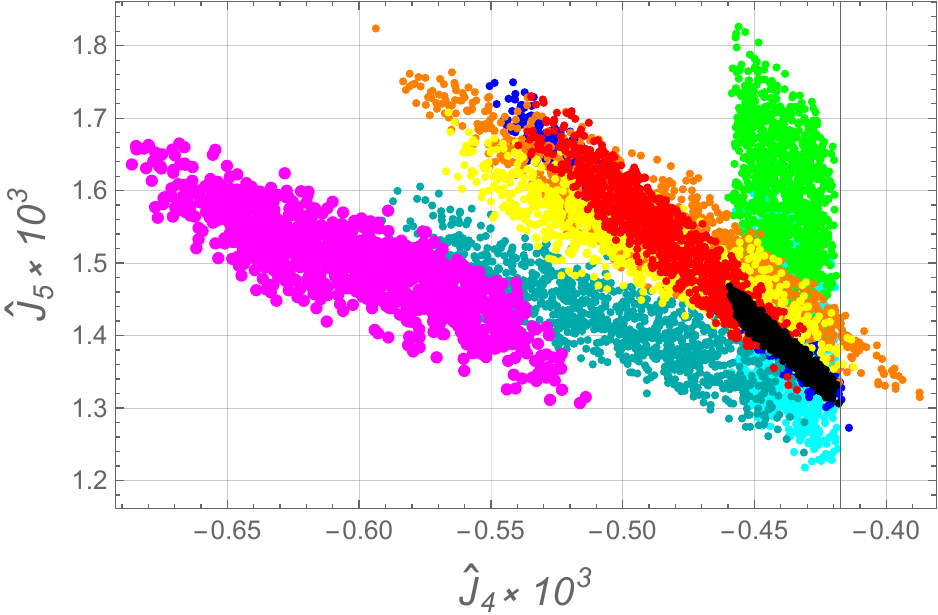}
\caption{Selected correlations among normalized angular observables in the 2D NP scenarios.}
\label{corNP}
\end{figure}
\noindent 
Figure~\ref{corNP} shows selected pairwise correlations for these 2D scenarios together with the SM trajectory.  
\begin{table}[htbp]
  \centering
\setlength{\tabcolsep}{4pt}
\renewcommand{\arraystretch}{1.25}
\small
	\resizebox{\textwidth}{!}{%
\begin{tabular}{|c|c|c|c|c|c|}
		\hline
		Observable 
		& SM 
		& $(C_{V}^{L},\, C_{S}^{L}=-4C_{T})$ 
		& $(C_{S}^{L},\, C_{S}^{R})$ 
		& $(C_{V}^{L},\, C_{S}^{R})$ 
		& $(\text{Re}[C_S^L = 4C_T], \text{Im}[C_S^L = 4C_T])$ \\ 
		\hline

$\frac{d\mathcal{B}}{dw} \times 10^{3}$
		 & $24.139^{+1.965}_{-1.860}$
		      & $26.984^{+2.194}_{-2.077}$ 
		      & $26.949^{+1.968}_{-1.853}$
		      & $26.970^{+2.192}_{-2.074}$
		      & $27.092^{+2.180}_{-2.053}$ \\ \hline

		$\hat J_{1s}\times10^{3}$ 
		& $3.963^{+0.135}_{-0.133}$ 
		& $4.433^{+0.150}_{-0.148}$ 
		& $3.963^{+0.135}_{-0.133}$ 
		& $4.419^{+0.151}_{-0.148}$ 
		& $4.620^{+0.177}_{-0.171}$ \\ \hline
		
		$\hat J_{1c}\times10^{3}$ 
		& $7.717^{+0.124}_{-0.128}$ 
		& $8.611^{+0.137}_{-0.142}$ 
		& $10.021^{+0.013}_{-0.000}$ 
		& $8.649^{+0.137}_{-0.141}$ 
		& $8.416^{+0.072}_{-0.073}$ \\ \hline
		
		$\hat J_{2s}\times10^{3}$ 
		& $0.565^{+0.019}_{-0.019}$ 
		& $0.623^{+0.022}_{-0.021}$ 
		& $0.565^{+0.019}_{-0.019}$ 
		& $0.623^{+0.022}_{-0.021}$ 
		& $0.489^{+0.012}_{-0.013}$ \\ \hline
		
		$\hat J_{2c}\times10^{3}$ 
		& $-1.600^{+0.028}_{-0.027}$ 
		& $-1.784^{+0.031}_{-0.030}$ 
		& $-1.600^{+0.028}_{-0.027}$ 
		& $-1.784^{+0.031}_{-0.030}$ 
		& $-1.541^{+0.032}_{-0.031}$ \\ \hline
		
		$\hat J_{3}\times10^{3}$ 
		& $-0.876^{+0.020}_{-0.020}$ 
		& $-0.977^{+0.022}_{-0.022}$ 
		& $-0.876^{+0.020}_{-0.020}$ 
		& $-0.977^{+0.022}_{-0.022}$ 
		& $-0.822^{+0.026}_{-0.027}$ \\ \hline
		
		$\hat J_{4}\times10^{3}$ 
		& $1.253^{+0.029}_{-0.030}$ 
		& $1.398^{+0.033}_{-0.033}$ 
		& $1.253^{+0.029}_{-0.030}$ 
		& $1.398^{+0.033}_{-0.033}$ 
		& $1.176^{+0.031}_{-0.031}$ \\ \hline
		
		$\hat J_{5}\times10^{3}$ 
		& $3.955^{+0.137}_{-0.136}$ 
		& $4.406^{+0.152}_{-0.146}$ 
		& $4.856^{+0.104}_{-0.099}$ 
		& $4.431^{+0.152}_{-0.151}$ 
		& $4.185^{+0.113}_{-0.110}$ \\ \hline
		
		$\hat J_{6s}\times10^{3}$ 
		& $2.917^{+0.149}_{-0.145}$ 
		& $3.245^{+0.165}_{-0.161}$ 
		& $2.917^{+0.149}_{-0.145}$ 
		& $3.252^{+0.166}_{-0.162}$ 
		& $2.448^{+0.087}_{-0.087}$ \\ \hline
		
		$\hat J_{6c}\times10^{3}$ 
		& $-5.775^{+0.101}_{-0.098}$ 
		& $-6.435^{+0.113}_{-0.109}$ 
		& $-8.329^{+0.012}_{-0.023}$ 
		& $-6.500^{+0.110}_{-0.107}$ 
		& $-6.481^{+0.039}_{-0.038}$ \\ \hline
		
		$\hat J_{7}\times10^{3}$ 
		& $---$ 
		& $---$ 
		& $---$ 
		& $---$ 
		& $0.295^{+0.026}_{-0.024}$ \\ \hline

 $R_{21s}$ 
		& $0.144^{+0.000}_{-0.000}$  
		& $0.144^{+0.000}_{-0.000}$  
		& $0.144^{+0.000}_{-0.000}$  
		&$0.144^{+0.000}_{-0.000}$ 
		& $0.111^{+0.001}_{-0.001}$ \\ \hline
        
	\end{tabular}
}%
\caption{Recoil-averaged theoretical predictions over the allowed $w$ region for the 2D NP benchmarks, evaluated at their quoted best-fit points and compared with the SM.}
\label{III}
\end{table}
A broad range of earlier studies has investigated explanations of flavor anomalies using leptoquark interactions, extended gauge sectors, scalar interactions, and related effective descriptions \cite{Alonso:2015sja,Calibbi:2015kma,Fajfer:2015ycq,Barbieri:2015yvd,Barbieri:2016las,Hiller:2016kry,Bhattacharya:2016mcc,Buttazzo:2017ixm,Kumar:2018kmr,Assad:2017iib,DiLuzio:2017vat,Calibbi:2017qbu}. Further analyses have explored flavor constraints, collider tests, and possible ultraviolet completions of these charged-current scenarios \cite{Bordone:2017bld,Barbieri:2017tuq,Blanke:2018sro,Greljo:2018tuh,Bordone:2018nbg,Matsuzaki:2018jui,Crivellin:2018yvo,DiLuzio:2018zxy,Biswas:2018snp,Deshpande:2012rr,Tanaka:2012nw,Sakaki:2013bfa}. Their phenomenological implications and model-building constraints have been discussed extensively in Refs.~\cite{Bauer:2015knc,Cai:2017wry,Crivellin:2017zlb,Altmannshofer:2017poe,Marzocca:2018wcf,He:2012zp,Greljo:2015mma,Boucenna:2016wpr,He:2017bft,Kalinowski:1990ba,Hou:1992sy,Kosnik:2012dj} and \cite{Biswas:2018iak,Crivellin:2012ye,Crivellin:2013wna,Celis:2012dk,Ko:2012sv,Crivellin:2015hha,Dhargyal:2016eri,Chen:2017eby,Iguro:2017ysu,Martinez:2018ynq,Biswas:2018jun}. The presence of this wider literature does not imply that every such realization produces the specific nonuniversal $C_V^R$ benchmark used here.

\begin{figure}[htbp]
\centering
\includegraphics[width=\textwidth]{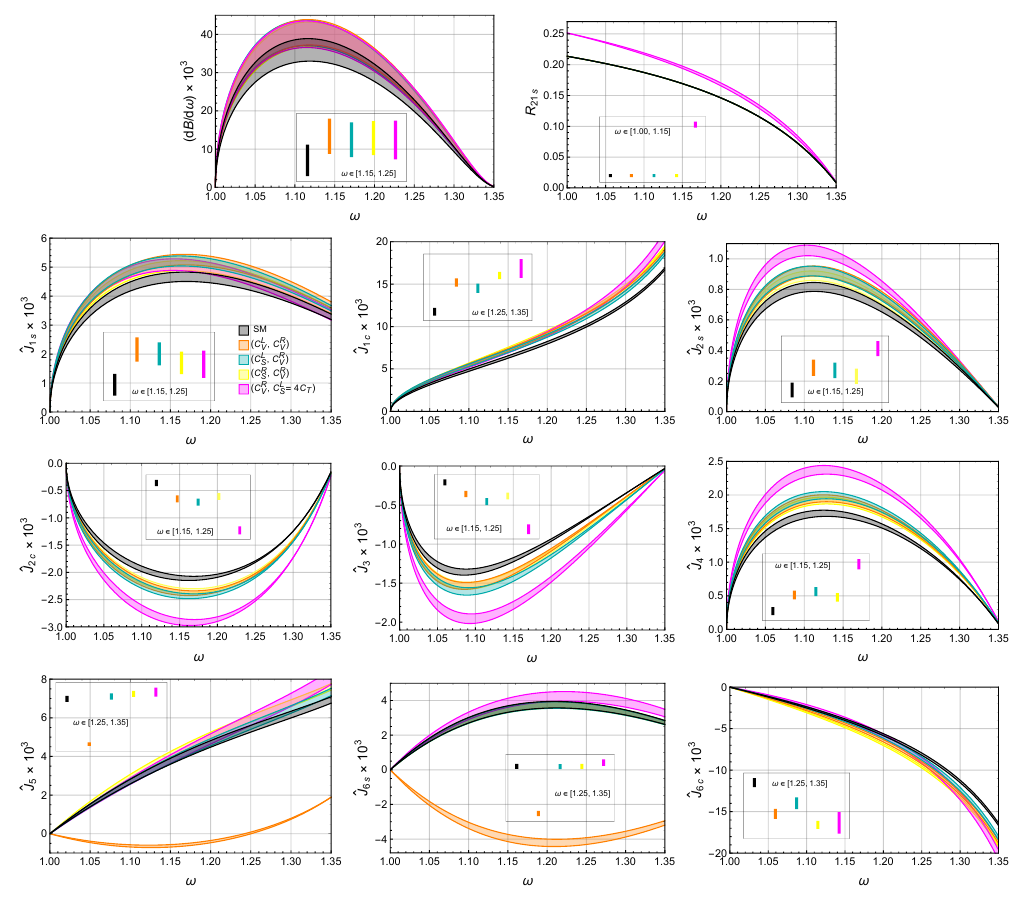}
\caption{Continuous recoil dependence for the 2D WET scenarios containing $C_V^R$. The combination $(C_V^R,C_S^L=4C_T)$ is an effective two-coefficient benchmark; the scalar--tensor relation is motivated by $R_2$-leptoquark model, whereas a nonuniversal $C_V^R$ is not generated in minimal dimension-six linear SMEFT.}
\label{2DGVR}
\end{figure}

\noindent\textbf{Scenario III}:\\
In Scenario~III, we study the 2D WET benchmarks containing $C_V^R$ namely $(C_V^L,C_V^R)$, $(C_S^L,C_V^R)$, $(C_S^R,C_V^R)$, and $(C_V^R,C_S^L=4C_T)$. Their recoil dependence is shown in Fig.~\ref{2DGVR}. The relation $C_S^L=4C_T$ is motivated by the high-scale matching relation of the $R_2$ leptoquark model \cite{Sakaki:2013bfa}; after the renormalization-group evolution to $m_b$, the scalar and tensor coefficients no longer satisfy the same numerical ratio. On the other hand, a lepton-nonuniversal $C_V^R$ is not generated by the minimal dimension-six linear SMEFT realization. Therefore the simultaneous $(C_V^R,C_S^L=4C_T)$ case is used here only as a phenomenological low-energy WET benchmark. The orange, dark-cyan, yellow, and magenta bands denote the four benchmark combinations, respectively, while the SM is shown in black.

\begin{figure}[htbp]
\centering
\includegraphics[width=15cm,height=5cm]{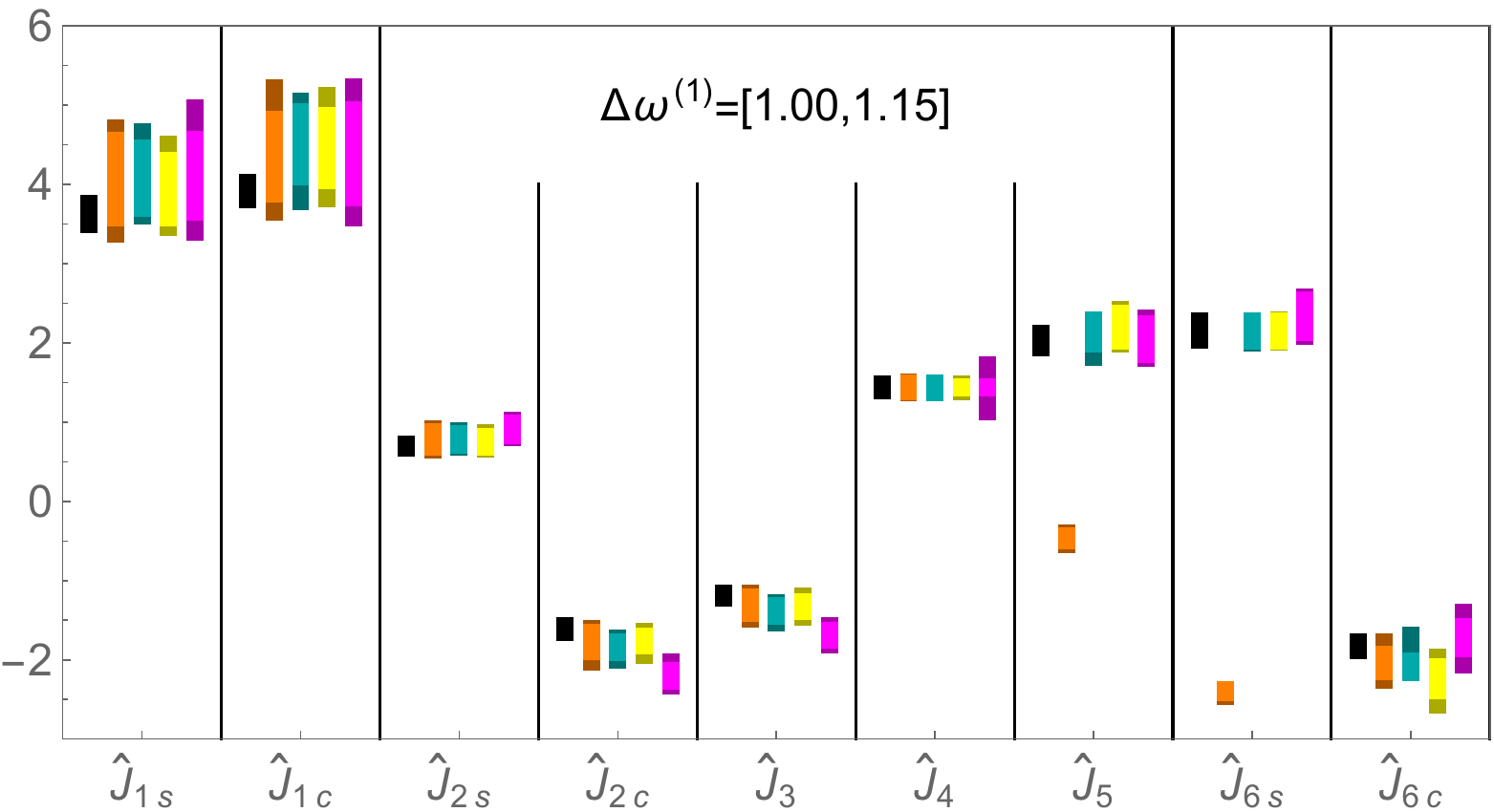}
    \includegraphics[width=15cm,height=5cm]{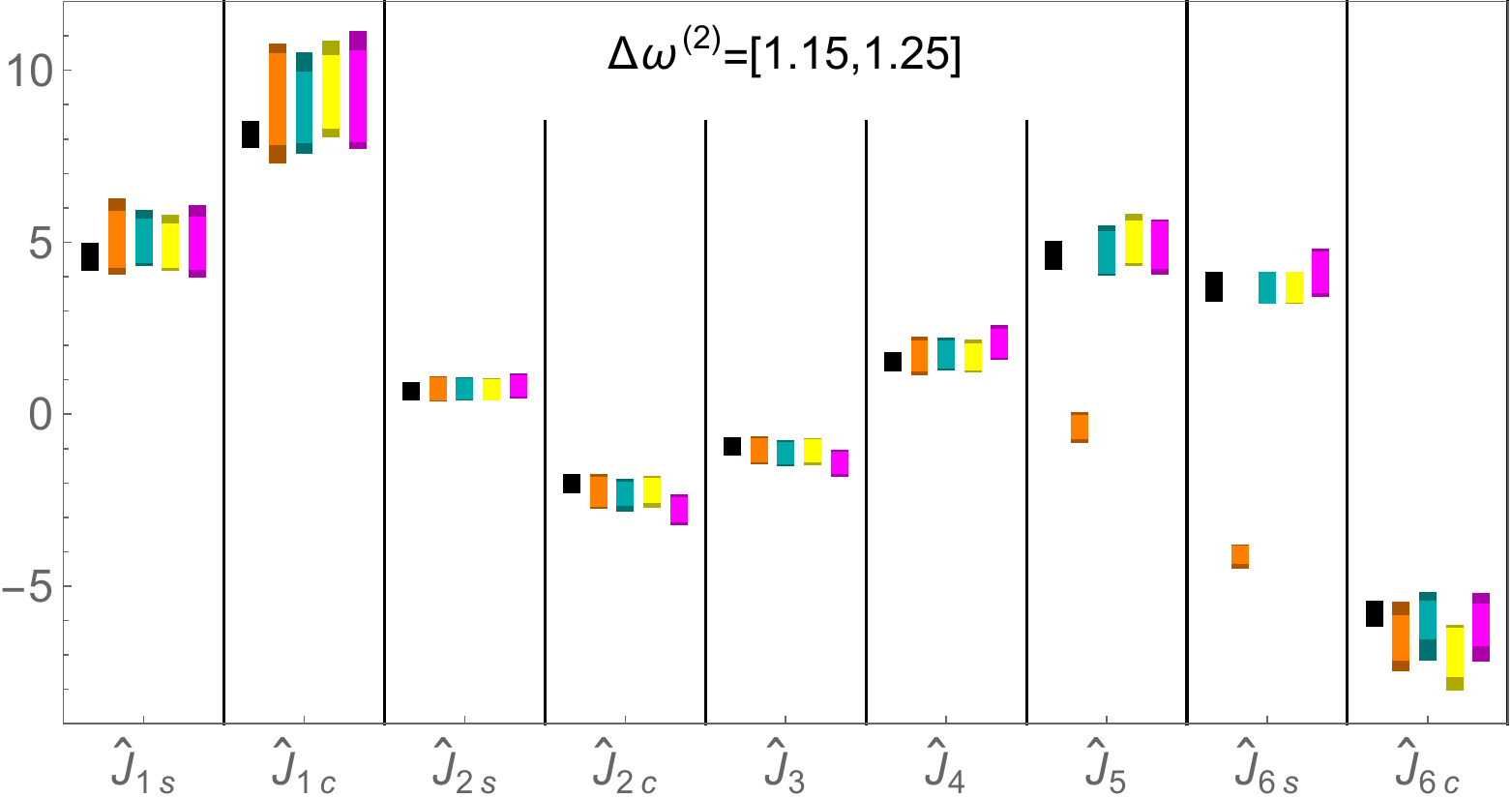}
    \includegraphics[width=15cm,height=5cm]{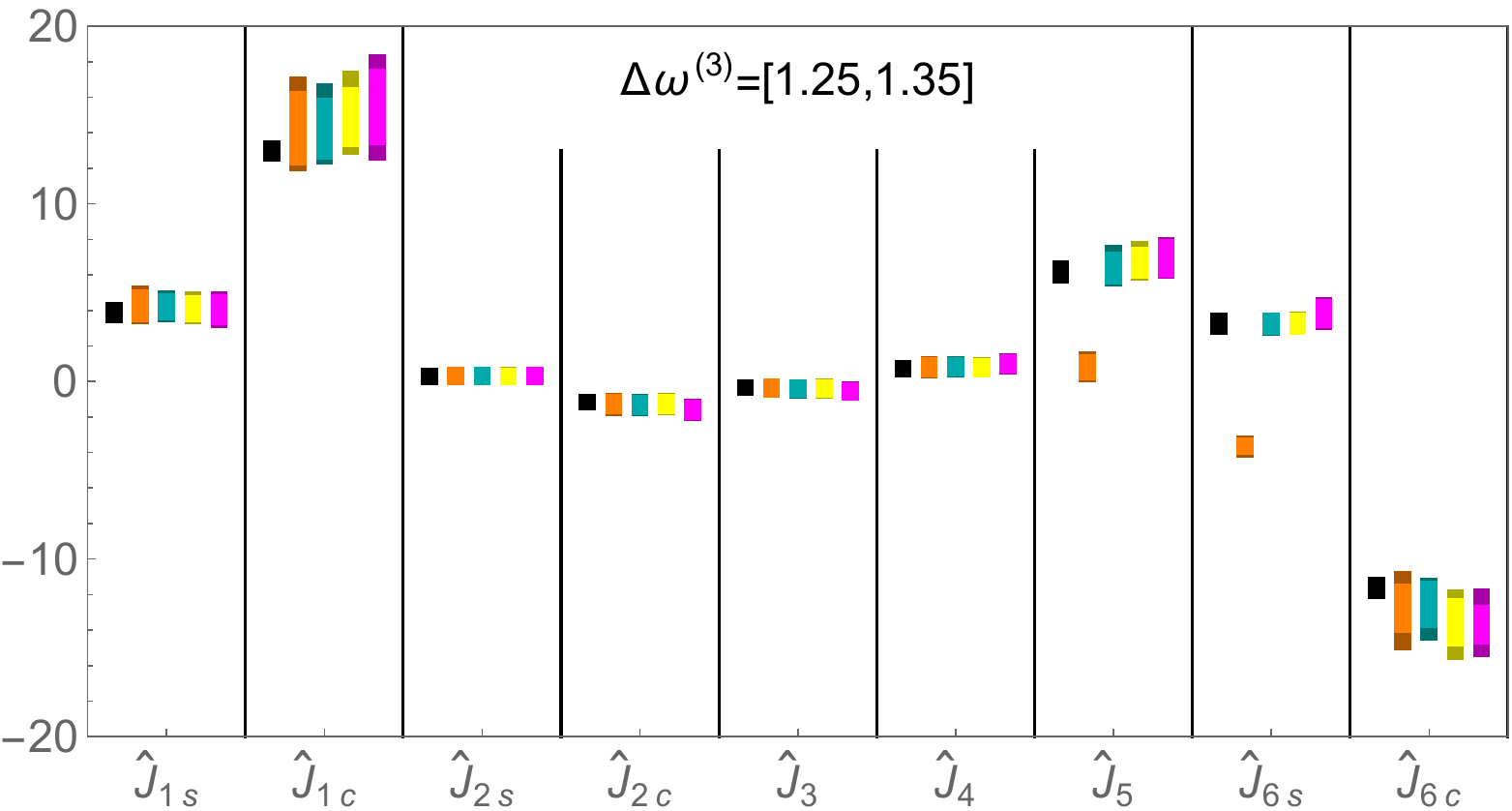} 
\caption{Bin-averaged $\hat J_i\times10^3$ for the 2D WET benchmarks containing $C_V^R$. The top, middle, and bottom panels correspond to $\Delta w^{(1)}=[1.00,1.15]$, $\Delta w^{(2)}=[1.15,1.25]$, and $\Delta w^{(3)}=[1.25,1.35]$, respectively.}
\label{2Dbarbinwisecvr}
\end{figure}

\noindent It can be seen from Fig.~\ref{2DGVR} that the $(C_V^R,C_S^L=4C_T)$ benchmark gives sizeable changes in $\hat J_{2s}$, $\hat J_{2c}$, $\hat J_3$, $\hat J_4$, $\hat J_5$, and $\hat J_{6c}$. A different pattern appears for $(C_V^L,C_V^R)$. In this case, the recoil-averaged $\hat J_{6s}$ and $\hat J_5$ both change sign, while $\hat J_5$ is also strongly suppressed in magnitude relative to the SM, as shown in Table~\ref{2Dgvr}. These effects originate from the interference between left- and right-handed vector amplitudes. The recoil-averaged values are summarized in Table~\ref{2Dgvr}, and the three-bin comparison is shown in Fig.~\ref{2Dbarbinwisecvr}.
\begin{table}[htbp]
  \centering
\setlength{\tabcolsep}{4pt}
\renewcommand{\arraystretch}{1.25}
\small
	
	\resizebox{\textwidth}{!}{%
\begin{tabular}{|c|c|c|c|c|c|}
		\hline
		Observable 
		& SM 
		& $(C_{V}^{L}, C_{V}^{R})$ 
		& $(C_{S}^{L}, C_{V}^{R})$ 
		& $(C_{S}^{R}, C_{V}^{R})$ 
		& $(C_{V}^{R}, C_{S}^{L}=4C_{T})$ \\ 
		\hline

$\frac{d\mathcal{B}}{dw} \times 10^{3}$
		 & $24.139^{+1.965}_{-1.860}$
		      & $27.232^{+2.216}_{-2.097}$ 
		      & $27.054^{+2.209}_{-2.093}$
		      & $26.930^{+2.147}_{-2.033}$
		      & $26.981^{+2.405}_{-2.538}$ \\ \hline
        
		$\hat J_{1s}\times10^{3}$ 
		& $3.963^{+0.135}_{-0.133}$ 
		& $4.466^{+0.152}_{-0.149}$ 
		& $4.423^{+0.144}_{-0.143}$ 
		& $4.287^{+0.142}_{-0.140}$ 
		& $4.288^{+0.183}_{-0.175}$ \\ \hline
		
		$\hat J_{1c}\times10^{3}$ 
		& $7.717^{+0.124}_{-0.128}$ 
		& $8.711^{+0.140}_{-0.145}$ 
		& $8.547^{+0.156}_{-0.162}$ 
		& $8.929^{+0.124}_{-0.126}$ 
		& $8.906^{+0.274}_{-0.274}$ \\ \hline
		
		$\hat J_{2s}\times10^{3}$ 
		& $0.565^{+0.019}_{-0.019}$ 
		& $0.637^{+0.022}_{-0.022}$ 
		& $0.633^{+0.020}_{-0.021}$ 
		& $0.613^{+0.021}_{-0.020}$ 
		& $0.715^{+0.021}_{-0.021}$ \\ \hline
		
		$\hat J_{2c}\times10^{3}$ 
		& $-1.600^{+0.028}_{-0.027}$ 
		& $-1.806^{+0.031}_{-0.031}$ 
		& $-1.849^{+0.032}_{-0.031}$ 
		& $-1.776^{+0.031}_{-0.030}$ 
		& $-2.214^{+0.040}_{-0.039}$ \\ \hline
		
		$\hat J_{3}\times10^{3}$ 
		& $-0.876^{+0.020}_{-0.020}$ 
		& $-0.990^{+0.023}_{-0.022}$ 
		& $-1.050^{+0.026}_{-0.026}$ 
		& $-0.999^{+0.024}_{-0.024}$ 
		& $-1.296^{+0.037}_{-0.037}$ \\ \hline
		
		$\hat J_{4}\times10^{3}$ 
		& $1.253^{+0.029}_{-0.030}$ 
		& $1.415^{+0.033}_{-0.033}$ 
		& $1.448^{+0.034}_{-0.034}$ 
		& $1.391^{+0.033}_{-0.033}$ 
		& $1.723^{+0.042}_{-0.042}$ \\ \hline
		
		$\hat J_{5}\times10^{3}$ 
		& $3.955^{+0.137}_{-0.136}$ 
		& $-0.070^{+0.042}_{-0.043}$ 
		& $4.060^{+0.151}_{-0.151}$ 
		& $4.331^{+0.136}_{-0.134}$ 
		& $4.260^{+0.229}_{-0.223}$ \\ \hline
		
		$\hat J_{6s}\times10^{3}$ 
		& $2.917^{+0.149}_{-0.145}$ 
		& $-3.273^{+0.163}_{-0.167}$ 
		& $2.900^{+0.148}_{-0.145}$ 
		& $2.908^{+0.149}_{-0.145}$ 
		& $3.282^{+0.224}_{-0.214}$ \\ \hline
		
		$\hat J_{6c}\times10^{3}$ 
		& $-5.775^{+0.101}_{-0.098}$ 
		& $-6.520^{+0.114}_{-0.111}$ 
		& $-6.149^{+0.143}_{-0.136}$ 
		& $-6.887^{+0.089}_{-0.088}$ 
		& $-6.320^{+0.235}_{-0.233}$ \\ \hline

$R_{21s}$
		& $0.144^{+0.000}_{-0.000}$  
		& $0.144^{+0.000}_{-0.000}$ 
		& $0.144^{+0.000}_{-0.000}$  
		& $0.144^{+0.000}_{-0.000}$ 
		& $0.167^{+0.002}_{-0.002}$ 
		\\ \hline
\end{tabular}
}%
\caption{Recoil-averaged theoretical predictions over the allowed $w$ region for the 2D NP benchmarks, evaluated at their quoted best-fit points and compared with the SM.
}
\label{2Dgvr}
\end{table}
\section{Conclusion}\label{con}
In this work, we have studied the complete four-fold angular distribution of $B^-\to D^{*0}(\to D\pi)\tau^-\bar\nu_\tau$ in a low-energy WET containing vector, scalar/pseudoscalar, and tensor interactions. For this purpose, we used the fixed 2024 Fit-A WC regions of Ref.~\cite{Yasmeen:2024PTEP} and studied the normalized angular coefficients as functions of the recoil variable $w$, their averages in three recoil bins, and selected correlations among them.

It can be seen from the 1D analysis that the vector scenarios generally produce the largest changes in the normalized angular coefficients among the benchmarks considered here. In the 2D analysis, the complex scalar--tensor and the right-handed-vector couplings generate characteristic recoil-dependent patterns. We also find that there is no single recoil bin that is most sensitive for all observables. The interval $1.15\leq w\leq1.25$ is important for several coefficients, while for other observables a larger separation appears at lower or higher recoil. This is one of the main reasons for presenting the results bin by bin rather than only over the full kinematic range.

An interesting result is obtained for $\hat J_7$. In the SM and in the real-WC couplings considered here this coefficient vanishes, whereas the complex scalar--tensor scenario generates a nonzero value through imaginary interference terms. Thus, $\hat J_7$ can provide a useful probe of complex NP couplings. However, a nonzero $\hat J_7$ should not by itself be called a measurement of CP violation. A CP-odd statement requires the corresponding CP-conjugate distribution and a treatment of possible absorptive phases \cite{Duraisamy:2013cp}.

The numerical predictions are based on the 2024 Fit-A WC benchmark regions and thus provide a reference analysis for the angular observables, rather than a new global fit including the latest Belle~II measurements. The matching-scale WCs are related to the low-energy coefficients through Eq.~\eqref{eq:RGE}; in particular, the scalar and tensor contributions are evolved together.

The full angular distribution provides information complementary to the LFU ratios. In particular, a combined measurement of the recoil dependence, the bin averages, and the correlations among the angular coefficients can help to distinguish different Lorentz structures if a deviation from the SM is observed. We hope that the predictions presented here will be useful for future analyses at Belle~II and LHCb.
\appendix
\section{Hadronic matrix elements}\label{helamp}
\noindent The hadronic matrix elements for $B\to D^*$ are parametrized as follows \cite{1}:
\begin{align}
\langle D^*(p', \epsilon) | \bar{c} \gamma_\mu b | B(p) \rangle 
		&= - \frac{2i V(q^2)}{m_B + m_{D^{*}}} 
			\, \epsilon_{\mu \alpha \beta \rho} \, p^{\alpha} p'^{\beta} \epsilon^{* \rho} \notag\\
\langle D^*(p', \epsilon) | \bar{c} \gamma_\mu \gamma_5 b | B(p) \rangle 
			&=  (m_B + m_{D^{*}}) A_1(q^2) \left( \epsilon^{*}_\mu - \frac{(\epsilon^* \cdot q)}{q^2} q_\mu \right) + 2 m_{D^{*}} \frac{(\epsilon^* \cdot q)}{q^2} q_\mu A_0(q^2)\notag \\
		&\quad - \frac{\epsilon^* \cdot q}{m_B + m_{D^{*}}} 
		\left[ (p + p')_\mu - \frac{ m_B^2 - m_{D^{*}}^{2}}{q^2} q_\mu \right] A_2(q^2) \notag\\
\langle D^*(p', \epsilon) | \bar{c} \gamma_5 b | B(p) \rangle 
		&= - \frac{2m_{D^{*}}}{m_b + m_c} (\epsilon^* \cdot q) A_0(q^2) \notag\\
	\langle D^*(p', \epsilon)| \bar{c}\sigma_{\mu\nu}b|B(p)\rangle
&=T_0(q^2)\frac{\epsilon^{*}\!\cdot q}{(m_B+m_{D^*})^2}\epsilon_{\mu\nu\alpha\beta}p^\alpha p^{\prime\beta}\notag\\
&\quad+T_1(q^2)\epsilon_{\mu\nu\alpha\beta}p^\alpha\epsilon^{*\beta}
+T_2(q^2)\epsilon_{\mu\nu\alpha\beta}p^{\prime\alpha}\epsilon^{*\beta}\notag\\
\langle D^*(p', \epsilon)| \bar{c}\sigma_{\mu\nu}\gamma_5 b|B(p)\rangle
&=iT_0(q^2)\frac{\epsilon^{*}\!\cdot q}{(m_B+m_{D^*})^2}(p_\mu p'_\nu-p_\nu p'_\mu)\notag\\
&\quad+iT_1(q^2)(p_\mu\epsilon^{*}_\nu-\epsilon^{*}_\mu p_\nu)
+iT_2(q^2)(p'_\mu\epsilon^{*}_\nu-\epsilon^{*}_\mu p'_\nu)\notag
\end{align}
\noindent In the SM, the angular coefficient functions are written in terms of the following helicity amplitudes \cite{1}:
\begin{align}
	H_{0} &= \frac{1}{2m_{D^{*}}(m_{B}+m_{D^{*}})\sqrt{q^{2}}}
\Big[(m_{B}+m_{D^{*}})^{2}(m_{B}^{2}-m_{D^{*}}^{2}-q^{2})A_{1}(q^{2})\notag\\
&\hspace{3.8cm}-\lambda(m_{B}^{2},m_{D^{*}}^{2},q^{2})A_{2}(q^{2})\Big] \notag \\
	H_{\pm} &= \frac{(m_{B}+m_{D^{*}})^{2}A_{1}(q^{2})
		\mp \sqrt{\lambda(m_{B}^{2},m_{D^{*}}^{2},q^{2})}V(q^{2})}{m_{B}+m_{D^{*}}} \notag \\
	H_{t} &= -\frac{\sqrt{\lambda(m_{B}^{2},m_{D^{*}}^{2},q^{2})}}{\sqrt{q^{2}}} A_{0}(q^{2})
\end{align}
For the tensor operator, the additional helicity amplitudes are written as
\begin{align}
H_{\pm}^{NP} & = \frac{1}{\sqrt{q^{2}}} \left\{ q^{2}(T_{1}(q^{2}) - T_{2}(q^{2})) + (m_{B}^{2} - m_{D^{*}}^{2} \pm \sqrt{\lambda(m_{B}^{2},m_{D^{*}}^{2},q^{2})})(T_{1}(q^{2}) + T_{2}(q^{2})) \right\}\notag \\
H_{L}^{NP} & = 4 \left\{ \frac{\lambda(m_{B}^{2},m_{D^{*}}^{2},q^{2})}{m_{D^{*}}(m_{B}+m_{D^{*}})^{2}}T_{0}(q^{2}) + 2\frac{m_{B}^{2} + m_{D^{*}}^{2} - q^{2}}{m_{D^{*}}}T_{1}(q^{2}) + 4m_{D^{*}}T_{2}(q^{2}) \right\}.\notag
\end{align}
The form factors can be related to the heavy-quark basis functions $h_i(w)$ as \cite{14of61}:
\begin{align}
V(q^{2}) &= \frac{m_{B} + m_{D^{*}}}{2\sqrt{m_{B}m_{D^{*}}}}\,h_{V}(w) \notag \\
A_{1}(q^{2}) &= \sqrt{m_{B}m_{D^{*}}}\,\frac{w + 1}{m_{B} + m_{D^{*}}}\,h_{A_{1}}(w) \notag \\	A_{2}(q^{2}) &= \frac{m_{B} + m_{D^{*}}}{2\sqrt{m_{B}m_{D^{*}}}}\,\left[h_{A_{3}}(w) + \frac{m_{D^{*}}}{m_{B}}\,h_{A_{2}}(w)\right] \notag \\
A_{0}(q^{2}) &= \frac{1}{2\sqrt{m_{B}m_{D^{*}}}}\,[m_{B}(w + 1)h_{A_{1}}(w) - (m_{B} - m_{D^{*}}w)h_{A_{2}}(w) - (m_{B}w - m_{D^{*}})h_{A_{3}}(w)] \notag\\
T_{0}(q^{2}) &= -\frac{(m_{B} + m_{D^{*}})^{2}}{m_{B}m_{D^{*}}}\,\sqrt{\frac{m_{D^{*}}}{m_{B}}}h_{T_{3}}(w) \notag\\
T_{1}(q^{2}) &= \sqrt{\frac{m_{D^{*}}}{m_{B}}}\,(h_{T_{1}}(w) + h_{T_{2}}(w)) \notag \\
T_{2}(q^{2}) &= \sqrt{\frac{m_{B}}{m_{D^{*}}}}\,(h_{T_{1}}(w) - h_{T_{2}}(w))
\end{align}
\section{Angular Coefficient Functions}\label{angcoeff}
Angular coefficient functions for the SM, NP, and their interference (INT) terms are given by \cite{1}. Here $P$, $T$, and $R$ denote pseudoscalar, tensor, and right-handed-vector structures, respectively; $PR$, $PT$, and $RT$ denote their interference terms. The left-handed vector operator is not listed separately because it has the same Lorentz structure as the SM charged-current interaction and is included through $|1+ {C_V^L}|^2 I_i^{SM}$.
\begin{table}[htbp]
\centering
\setlength{\tabcolsep}{12pt}
\renewcommand{\arraystretch}{1.2}    
\begin{tabular}{c p{7.2cm}}
\hline
$i$ & $I_i^{\mathrm{SM}}$ \\
\noalign{\smallskip} \hline
$I_{1s}$ & $\frac{1}{2}(H_+^2 + H_-^2)(m_{\ell}^2 + 3 q^2)$ \\
$I_{1c}$ & $4 m_{\ell}^2 H_t^2 + 2 H_0^2 (m_{\ell}^2 + q^2)$ \\
$I_{2s}$ & $- \frac{1}{2}(H_+^2 + H_-^2)(m_{\ell}^2 - q^2)$ \\
$I_{2c}$ & $2 H_0^2 (m_{\ell}^2 - q^2)$ \\
$I_{3}$  & $2 H_+ H_- (m_{\ell}^2 - q^2)$ \\
$I_{4}$  & $H_0 (H_+ + H_-) (m_{\ell}^2 - q^2)$ \\
$I_{5}$  & $-2 H_t (H_+ + H_-) m_{\ell}^2 - 2 H_0 (H_+ - H_-) q^2$ \\
$I_{6s}$ & $2 (H_+^2 - H_-^2) q^2$ \\
$I_{6c}$ & $- 8 H_t H_0 m_{\ell}^2$ \\
$I_{7}$  & $0$ \\
$I_{8}$  & $0$ \\
$I_{9}$  & $0$ \\
\hline
\end{tabular}
\caption{SM angular coefficient functions for $B^-\to D^*(P_1P_2)\ell^-\bar\nu_\ell$.}
\label{tab:SM}
\end{table}
\begin{table}[htbp]
\centering
\renewcommand{\arraystretch}{1.0}
\begin{tabular}{c@{\hspace{2cm}}p{6.5cm}p{6.5cm}}
\hline
\noalign{\medskip}
$i$ & $I_i^{\mathrm{NP},R}$ & $I_i^{\mathrm{INT},R}$ \\
\noalign{\medskip}
\hline
\noalign{\smallskip}
$I_{1s}$ & $\frac{1}{2}(H_+^2 + H_-^2)(m_{\ell}^2 + 3 q^2)$ & $-H_- H_+ (m_\ell^2 + 3 q^2)$\\
\noalign{\medskip}
$I_{1c}$ & $4 m_{\ell}^2 H_t^2 + 2 H_0^2 (m_{\ell}^2 + q^2)$& $-2 (2 H_t^2 m_\ell^2 + H_0^2 (m_\ell^2 + q^2))$\\
\noalign{\medskip}
$I_{2s}$ & $- \frac{1}{2}(H_+^2 + H_-^2)(m_{\ell}^2 - q^2)$ & $H_- H_+ (m_{\ell}^2 - q^2)$ \\
\noalign{\medskip}
$I_{2c}$ & $2 H_0^2 (m_{\ell}^2 - q^2)$ & $-2H_0^2 (m_{\ell}^2 - q^2)$ \\
\noalign{\medskip}
$I_{3}$ & $2 H_+ H_- (m_{\ell}^2 - q^2)$ & $-(H_+^2 + H_-^2) (m_{\ell}^2 - q^2)$\\
\noalign{\medskip}
$I_{4}$ & $H_0 (H_+ + H_-) (m_{\ell}^2 - q^2)$ & $-H_0(H_+ + H_-) (m_{\ell}^2 - q^2)$ \\
\noalign{\medskip}
$I_{5}$ & $-2 H_t (H_+ + H_-) m_{\ell}^2 + 2 H_0 (H_+ - H_-) q^2$ & $2 H_t (H_+ + H_-) m_{\ell}^2$\\
\noalign{\medskip}
$I_{6s}$ & $- 2 (H_+^2 - H_-^2) q^2$ &  $0$\\
\noalign{\medskip}
$I_{6c}$ & $- 8 H_t H_0 m_{\ell}^2$ & $8H_0 H_t m_\ell^2$\\
\noalign{\medskip}
$I_{7}$ & $0$ & $2(H_+-H_-)H_t m_\ell^2$\\
\noalign{\medskip}
$I_{8}$ & $0$ & $-H_0(H_+-H_-)(m_{\ell}^2 - q^2)$\\
\noalign{\medskip}
$I_{9}$ & $0$ & $-(H_+^2 - H_-^2) (m_{\ell}^2 - q^2)$\\
\noalign{\medskip}
\hline
\end{tabular}
\caption{Angular coefficient functions for the decay \( B^- \to D^{*}(P_1 P_2)\, \ell^- \bar{\nu}_\ell \), including contributions from New Physics (NP) via the \( R \) operator, as well as interference terms between the Standard Model (SM) and NP involving the same operator.}
\label{tab:R}
\end{table}

\begin{table}[htbp]
\centering
\renewcommand{\arraystretch}{1.0} 
\setlength{\tabcolsep}{5pt} 
\begin{tabular}{c@{\hspace{2cm}}p{6.5cm}p{6.5cm}}
\hline
$i$ & \rule{0pt}{15pt}$I_i^{\mathrm{NP},P}$ & $I_i^{\mathrm{INT},P}$ \\
\hline
$I_{1s}$ & $0$ & $0$ \\
$I_{1c}$ & $4 H_t^2 \dfrac{q^4}{(m_b + m_c)^2}$ & $4 H_t^2 \dfrac{m_{\ell} q^2}{m_b + m_c}$ \\
$I_{2s}$ & $0$ & $0$ \\
$I_{2c}$ & $0$ & $0$ \\
$I_3$    & $0$ & $0$ \\
$I_4$    & $0$ & $0$ \\
$I_5$    & $0$ & $-H_t(H_+ + H_-) \dfrac{m_{\ell} q^2}{m_b + m_c}$ \\
$I_{6s}$ & $0$ & $0$ \\
$I_{6c}$ & $0$ & $-4 H_t H_0 \dfrac{m_{\ell} q^2}{m_b + m_c}$ \\
$I_7$    & $0$ & $-H_t(H_+ - H_-) \dfrac{m_{\ell} q^2}{m_b + m_c}$ \\
$I_8$    & $0$ & $0$ \\
$I_9$    & $0$ & $0$ \\
\hline
\end{tabular}
\caption{Angular coefficient functions for the decay \( B^- \to D^{*}(P_1 P_2)\, \ell^- \bar{\nu}_\ell \), including contributions from New Physics (NP) involving the \( P \) operator, along with interference terms between the Standard Model (SM) and NP from the same operator.}
\label{tab:P}
\end{table}
\begin{table}[htbp]
\centering
\begin{tabular}{c@{\hspace{1cm}}p{6.8cm}@{\hspace{1cm}}p{8.1cm}}
\hline
\noalign{\medskip}
$i$ & $I_i^{\mathrm{NP},T}$ & $I_i^{\mathrm{INT},T}$ \\
\noalign{\medskip}
\hline
\noalign{\medskip}
$I_{1s}$ & $2[(H_+^{\mathrm{NP}})^2+(H_-^{\mathrm{NP}})^2](3 m_\ell^2 + q^2)$ & $-4 ( H_+^{\mathrm{NP}} H_+ + H_-^{\mathrm{NP}} H_- ) m_\ell \sqrt{q^2}$ \\
$I_{1c}$ & $\frac{1}{8} (H_L^{\mathrm{NP}})^2 (m_\ell^2 + q^2)$ & $- H_L^{\mathrm{NP}} H_0 m_\ell \sqrt{q^2}$ \\
$I_{2s}$ & $2[(H_+^{\mathrm{NP}})^2+(H_-^{\mathrm{NP}})^2](m_\ell^2 - q^2)$ & $0$ \\
$I_{2c}$ & $\frac{1}{8} (H_L^{\mathrm{NP}})^2 (q^2 - m_\ell^2)$ & $0$ \\
$I_{3}$  & $8 H_+^{\mathrm{NP}} H_-^{\mathrm{NP}} (q^2 - m_\ell^2)$ & $0$ \\
$I_{4}$  & $\frac{1}{2} H_L^{\mathrm{NP}} (H_+^{\mathrm{NP}} + H_-^{\mathrm{NP}}) (q^2 - m_\ell^2)$ & $0$ \\
$I_{5}$  & $- H_L^{\mathrm{NP}} (H_+^{\mathrm{NP}} - H_-^{\mathrm{NP}}) m_\ell^2$ & $\frac{1}{4} [H_L^{\mathrm{NP}} (H_+ - H_-) + 8 H_+^{\mathrm{NP}} (H_t + H_0) + 8 H_-^{\mathrm{NP}}(H_t - H_0)] m_\ell \sqrt{q^2}$ \\
$I_{6s}$ & $8 [(H_+^{\mathrm{NP}})^2 - (H_-^{\mathrm{NP}})^2] m_\ell^2$ & $-4 ( H_+^{\mathrm{NP}} H_+ - H_-^{\mathrm{NP}} H_- ) m_\ell \sqrt{q^2}$ \\
$I_{6c}$ & $0$ & $H_L^{\mathrm{NP}} H_t m_\ell \sqrt{q^2}$ \\
$I_{7}$  & $0$ & $\frac{1}{4} [H_L^{\mathrm{NP}} (H_+ + H_-) - 8 H_+^{\mathrm{NP}} (H_t + H_0) + 8 H_-^{\mathrm{NP}}(H_t - H_0)] m_\ell \sqrt{q^2}$ \\
$I_{8}$  & $0$ & $0$ \\
$I_{9}$  & $0$ & $0$ \\
\noalign{\medskip}
\hline
\end{tabular}
\caption{Angular coefficient functions for the decay \( B^- \to D^{*}(P_1 P_2)\, \ell^- \bar{\nu}_\ell \), incorporating contributions from New Physics (NP) via the \( T \) operator, as well as interference terms between the Standard Model (SM) and NP involving the same operator.}
\label{tab:T}
\end{table}

\begin{table}[htbp]
\centering
\scriptsize
\renewcommand{\arraystretch}{1.0}
\setlength{\tabcolsep}{2pt}
\resizebox{\textwidth}{!}{%
\begin{tabular}{cccc}
\hline
$i$ & $I_i^{\mathrm{INT},PR}$ & $I_i^{\mathrm{INT},RT}$ & $I_i^{\mathrm{INT},PT}$ \\
\noalign{\medskip}
\hline
\noalign{\medskip}
$I_{1s}$ & $0$  & $4(H_-^{\mathrm{NP}} H_+ + H_- H_+^{\mathrm{NP}}) m_\ell \sqrt{q^2}$  & $0$ \\
\noalign{\medskip}
$I_{1c}$ & $-4H_t^2 m_\ell \frac{ q^2}{m_b + m_c}$ & $H_0\, H_L^{\mathrm{NP}} m_\ell \sqrt{q^2}$ & $0$ \\
\noalign{\medskip}
$I_{2s}$ & $0$ & $0$ & $0$ \\
\noalign{\medskip}
$I_{2c}$ & $0$ & $0$ & $0$ \\
\noalign{\medskip}
$I_{3}$ & $0$ & $0$ & $0$ \\
\noalign{\medskip}
$I_{4}$ & $0$ & $0$ & $0$ \\
\noalign{\medskip}
$I_{5}$ & $(H_+ + H_-) H_t m_\ell \frac{ q^2}{m_b + m_c}$ &
$\frac{1}{4} [H_L^{\mathrm{NP}} (H_+ - H_-) - 8 H_+^{\mathrm{NP}} (H_t + H_0) - 8 H_-^{\mathrm{NP}}(H_t - H_0)] m_\ell \sqrt{q^2}$ &
$2 H_t (H_+^{\mathrm{NP}} + H_-^{\mathrm{NP}}) \frac{ (q^2)^{3/2}}{m_b + m_c}$ \\
\noalign{\medskip}
$I_{6s}$ & $0$ & $4(-H_-^{\mathrm{NP}} H_+ + H_- H_+^{\mathrm{NP}}) m_\ell \sqrt{q^2}$ & $0$ \\
\noalign{\medskip}
$I_{6c}$ & $4 H_0 H_t m_\ell \frac{ q^2}{m_b + m_c}$ & $- H_t\, H_L^{\mathrm{NP}} m_\ell \sqrt{q^2}$ &
$H_t\, H_L^{\mathrm{NP}} \frac{ (q^2)^{3/2}}{m_b + m_c}$ \\
\noalign{\medskip}
$I_{7}$ & $-H_t (H_+ - H_-) m_\ell \frac{ q^2}{m_b + m_c}$ &
$\frac{1}{4} [H_L^{\mathrm{NP}} (H_+ + H_-) - 8 H_+^{\mathrm{NP}} (H_t + H_0) + 8 H_-^{\mathrm{NP}}(H_t - H_0)] m_\ell \sqrt{q^2}$ &
$2 H_t (H_+^{\mathrm{NP}} - H_-^{\mathrm{NP}}) \frac{ (q^2)^{3/2}}{m_b + m_c}$ \\
\noalign{\medskip}
$I_{8}$ &$0$  & $0$& $0$\\
\noalign{\medskip}
$I_{9}$ & $0$ &$0$  &  $0$\\
\noalign{\medskip}
\hline
\end{tabular}
}%
\caption{Angular coefficient functions for the decay \( B^- \to D^{*}(P_1 P_2)\, \ell^- \bar{\nu}_\ell \), showing interference effects between different New Physics operators: $PR$, $RT$, and $PT$.}
\label{tab:intvari}
\end{table}

\end{document}